%% file: main.tex
\documentclass[11pt,a4paper]{article}
\usepackage[T1]{fontenc}
\usepackage{lmodern}
\usepackage[margin=24mm,top=22mm,footskip=12mm]{geometry}
\usepackage{amsmath,amssymb,physics,tensor}
\usepackage{microtype,titlesec,xcolor}
\usepackage[numbers,sort&compress]{natbib}
\usepackage[hidelinks,bookmarksnumbered,bookmarksdepth=3]{hyperref}
\hypersetup{
  pdftitle={An Extended Dirac\textendash Bergmann Algorithm and the Degrees of Freedom of Coincident f(Q) Gravity},
  pdfauthor={Kun Hu, Yipeng Liu}
}

\newcommand{\Q}{\mathcal{Q}}
\newcommand{\Co}{\mathcal{C}}
\newcommand{\Dc}{\mathcal{D}}
\newcommand{\ids}[1]{\indices{#1}}
\newcommand{\B}{\mathcal{B}}
\newcommand{\M}{\mathcal{M}}
\newcommand{\La}{\mathcal{L}}
\newcommand{\rankof}{\operatorname{rank}}

\providecommand{\doi}[1]{\href{https://doi.org/#1}{doi:\,\nolinkurl{#1}}}
\numberwithin{equation}{section}
\allowdisplaybreaks[2]
\titleformat{\section}{\large\bfseries}{\thesection}{.8em}{}
\titleformat{\subsection}{\normalsize\bfseries}{\thesubsection}{.8em}{}
\titleformat{\subsubsection}{\normalsize\bfseries}{\thesubsubsection}{.8em}{}
\titleformat{\paragraph}[block]{\normalsize\bfseries}{}{0pt}{}
\titleformat{\subparagraph}[runin]{\normalsize\bfseries}{}{0pt}{}
\titlespacing*{\section}{0pt}{2.8ex plus 1ex minus .4ex}{1.4ex}
\titlespacing*{\subsection}{0pt}{2.4ex plus .8ex minus .3ex}{1.2ex}
\titlespacing*{\subsubsection}{0pt}{2ex plus .6ex minus .3ex}{1ex}
\titlespacing*{\paragraph}{0pt}{1.8ex plus .6ex minus .3ex}{.8ex}
\titlespacing*{\subparagraph}{0pt}{1.4ex plus .5ex minus .3ex}{.65em}

\makeatletter
\renewcommand{\maketitle}{%
  \begingroup
  \centering
  {\@title\par}
  \vspace{.65em}
  {\large\begin{tabular}[t]{c}\@author\end{tabular}\par}
  \endgroup
  \vspace{.65em}}
\makeatother
\renewenvironment{abstract}
  {\small\begin{list}{}{\leftmargin=1.5em\rightmargin=1.5em\topsep=0pt}%
   \item\relax\textbf{Abstract.}\enspace\ignorespaces}
  {\end{list}}
\newenvironment{acknowledgments}
  {\phantomsection
   \section*{Acknowledgments}%
   \addcontentsline{toc}{section}{Acknowledgments}}
  {\par}

\title{\fontsize{15.5pt}{18pt}\selectfont\bfseries An Extended Dirac--Bergmann Algorithm and\\
  the Degrees of Freedom of Coincident $f(\Q)$ Gravity}
\author{Kun Hu\textsuperscript{1,2}\qquad Yipeng Liu\textsuperscript{3}\\[.55em]
  \small\itshape\textsuperscript{1}Hubei University of Education, Wuhan 430205, China\\
  \small\itshape\parbox[c]{.56\linewidth}{\centering
    \textsuperscript{2}Key Laboratory of Quark and Lepton Physics (MOE), Central China Normal University, Wuhan 430079, China}\\[.2em]
  \small\itshape\textsuperscript{3}Huazhong University of Science and Technology}
\date{}

\begin{document}
\maketitle
\begin{abstract}
When primary constraints involve spatial derivatives of the fields, their consistency conditions may become partial differential equations (PDEs) for the Lagrange multipliers, precluding the direct application of the conventional algebraic procedure of the Dirac--Bergmann (BD) algorithm for counting physical degrees of freedom (D.o.f.).
In this work, we extend the BD algorithm to a class of such field theories.
We investigate the existence and uniqueness of solutions to the multiplier equations by analyzing the zero modes of the primary constraint operator.
Its left zero modes yield compatibility conditions that may give rise to secondary constraints, while its right zero modes characterize the remaining freedom in the multipliers.
When the relevant operators are invariant under spatial translations, we derive a formula for counting the physical D.o.f.\ of each momentum mode and show that different momentum modes of the same theory can have different numbers of physical D.o.f.
Applying the extended BD algorithm to four-dimensional vacuum $f(\Q)$ gravity in the coincident gauge, we find that all spatial derivatives of the Lagrange multipliers cancel in the primary consistency conditions.
On a nondegenerate branch, all six constraints are second class, leaving eight physical D.o.f.
We also obtain explicit expressions for all five Lagrange multipliers.
\end{abstract}

\clearpage
\tableofcontents
\clearpage

\input{introduction}
\clearpage
\input{dirac}
\input{dof}
\input{gauge-fixing}
\clearpage
\input{conclusions}

\begin{acknowledgments}
This work was supported by the Open Fund of the Key Laboratory of Quark and Lepton Physics (MOE), Central China Normal University (Grant No.~QLPL2025P01).
\end{acknowledgments}

\clearpage
\appendix
\addtocontents{toc}{\protect\setcounter{tocdepth}{1}}
\input{app-hessian}
\input{app-bd}
\input{app-scalars}
\addtocontents{toc}{\protect\setcounter{tocdepth}{3}}

\clearpage
\phantomsection
\addcontentsline{toc}{section}{References}
\bibliographystyle{unsrtnat}
\bibliography{refs}
\end{document}

%% file: introduction.tex
\section{Introduction}
\label{sec:introduction}

Modifications of general relativity may introduce dynamical instabilities that remain hidden in the linearized theory.
A classic example is the Boulware--Deser ghost in massive gravity.
In four spacetime dimensions, the linear Fierz--Pauli theory describes the five polarizations of a massive spin-2 field.
A generic nonlinear extension, however, loses the constraint that eliminates the sixth mode, leaving the Hamiltonian unbounded from below~\cite{BoulwareDeser1972}.
Determining the number of degrees of freedom (D.o.f.) of the full nonlinear theory is therefore a fundamental step in assessing the physical viability of a modified theory of gravity.

This issue is equally important in cosmology.
To understand the generation and evolution of primordial perturbations, we must identify the dynamical modes present in the early Universe.
On highly symmetric backgrounds, however, some D.o.f.\ of the full nonlinear theory may lose their kinetic terms in the quadratic action for perturbations and consequently disappear from the linear spectrum.
Their reappearance at higher orders in perturbation theory may signal strong coupling, calling into question the validity of the perturbative description.
An independent determination of the number of D.o.f.\ at the nonlinear level is therefore essential for interpreting the linear perturbation spectrum and identifying potential strong-coupling problems.

The Dirac--Bergmann (BD) algorithm provides a systematic method for counting the physical D.o.f.\ of a nonlinear theory~\cite{Dirac1964,Henneaux1992}.
For finite-dimensional systems, solving the linear algebraic equations arising from the consistency conditions allows us to determine the Lagrange multipliers and identify new constraints.
In field theory, however, primary constraints may involve spatial derivatives of the canonical variables, turning their consistency conditions into partial differential equations (PDEs) for the Lagrange multipliers~\cite{fq230802250}.
The conventional algebraic procedure can then no longer be applied directly.
For given spatial boundary conditions, do the multiplier equations admit a solution for every set of initial data satisfying the primary constraints?
If a solution exists, is it unique?
The first question concerns whether the initial data must satisfy further constraints, while the second concerns which field velocities can be uniquely determined by the existing consistency conditions.
Addressing these two questions and proceeding with the constraint analysis constitute the central challenge in extending the BD algorithm to such field theories.

This difficulty has attracted considerable attention in the study of $f(\Q)$ gravity.
In the symmetric teleparallel formulation of general relativity, the gravitational Lagrangian is linear in the nonmetricity scalar $\Q$~\cite{fq171003116}.
Replacing $\Q$ with a nonlinear function $f(\Q)$ provides a geometric mechanism for explaining the late-time accelerated expansion of the Universe~\cite{fq210415123}.
Cosmological perturbation analyses, however, have revealed potential ghost instabilities and strong-coupling problems in this theory~\cite{fq231104201,fq231105495}.
Understanding these dynamical issues requires us to address a more fundamental question.
\textbf{How many physical D.o.f.\ does nonlinear $f(\Q)$ gravity possess?}

\looseness=-1
Previous studies have reached different conclusions on this question.
In the coincident gauge, where the affine connection coefficients vanish, Hu, Katsuragawa, and Qiu first obtained eight D.o.f.\ using the BD algorithm~\cite{fq220412826}.
D'Ambrosio, Heisenberg, and Zentarra subsequently challenged this result on two grounds~\cite{fq230802250}.
They argued that spatial derivatives of the Lagrange multipliers survive in the primary consistency conditions, precluding a direct application of the conventional BD algorithm.
They further inferred from the rank-seven velocity Hessian that the theory admits at most seven D.o.f.
Tomonari and Bahamonde obtained six D.o.f.\ under their choice of spatial boundary conditions and discussed the circumstances under which the theory could admit seven~\cite{fq230806469,TomonariBahamondeErratum2024}.
Applying the Cartan--Kuranishi algorithm directly to the field equations, Heisenberg obtained seven D.o.f.~\cite{fq250918192}.
Chen, Chen, and Gao arrived at the same count in the $f(\Q)$ limit of a quadratic scalar--nonmetricity theory~\cite{fq251224298}.

\begingroup
\interlinepenalty=10000
The rank of the velocity Hessian counts the independent combinations of accelerations determined by the field equations, whereas terms linear in the velocities can contribute to the symplectic structure without affecting the Hessian~\cite{FaddeevJackiw1988}.
The relation between the rank of the velocity Hessian and the number of physical D.o.f.\ thus warrants further investigation.
Recently, Song, Chen, and Gao~\cite{fq261222079} revisited the Hamiltonian structure of nonlinear $f(\Q)$ gravity, recovered all eight canonical pairs, and discussed the origins of the discrepancies among previous D.o.f.\ counts and those obtained from linear perturbation theory.\par
\endgroup

The difficulties encountered in applying the BD algorithm to $f(\Q)$ gravity motivate two more general questions.
In field theories whose primary constraints involve spatial derivatives, what determines whether spatial derivatives of the Lagrange multipliers cancel in the primary consistency conditions?
When these derivatives survive, how can we proceed with the BD algorithm to determine the constraint structure and count the physical D.o.f.\ of the theory?
The first question concerns the range of applicability of the conventional BD algorithm to such field theories, while the second calls for an extension of the algorithm to systems in which the multipliers satisfy PDEs.

\looseness=-1
In addition to these methodological difficulties, the Hamiltonian analysis of $f(\Q)$ gravity also raises the issue of gauge fixing.
In the covariant formulation of the theory, the flat, torsion-free affine connection can be locally parametrized in terms of the first and second derivatives of four scalar fields~\cite{fq220201701}.
The presence of second time derivatives of these fields complicates a direct Hamiltonian analysis.
A common practice is therefore to impose the coincident gauge directly in the action before applying the BD algorithm~\cite{fq220412826,fq230806469,fq261222079}.
However, solving a gauge condition for a field and substituting the result into the action also removes the independent variation of that field.
If the remaining field equations fail to recover the restrictions imposed on the initial data by the original equations, this procedure may lead to a loss of constraints and consequently alter the number of physical D.o.f.~\cite{Motohashi2016Gauge}.
In Maxwell theory, for example, substituting the temporal gauge condition $A_0=0$ directly into the action removes Gauss's law, which arises as a secondary constraint in the original theory.
It is therefore necessary to examine whether imposing the coincident gauge directly in the action similarly alters the dynamical content of covariant $f(\Q)$~gravity.

In this work, we extend the BD algorithm to a class of field theories whose primary constraints involve spatial derivatives of the fields.
In Section~\ref{sec:bd-primary}, we derive the multiplier equations from a general class of actions and determine when spatial derivatives of the multipliers cancel.
Section~\ref{sec:bd-solvability} classifies these equations and analyzes their solvability.
When the multipliers satisfy PDEs, the left zero modes of the primary constraint operator yield compatibility conditions, while the right zero modes parametrize the freedom in the general solution.
Section~\ref{sec:bd-invariance} treats full-rank and rank-deficient momentum modes separately when the relevant operators are invariant under spatial translations.
We determine when secondary constraints arise, which combinations of multipliers their preservation fixes, and under what conditions the constraint chain closes.
We then classify the constraints and count the physical D.o.f.\ for each mode.

In Section~\ref{sec:coincident-dof}, we apply the extended BD algorithm to four-dimensional vacuum $f(\Q)$ gravity in the coincident gauge.
Starting from the Arnowitt--Deser--Misner (ADM) formulation, we track spatial derivatives of the multipliers in the consistency conditions and follow the constraint chain to closure.
This analysis yields the physical D.o.f.\ count and explicit expressions for the Lagrange multipliers.
Section~\ref{sec:gauge-fixing} uses Maxwell theory to illustrate how gauge fixing in the action can affect the constraint structure and the number of physical D.o.f.
We then examine the relation between $f(\Q)$ gravity in the coincident gauge and its covariant formulation.
Section~\ref{sec:conclusions} summarizes our results and outlines directions for future research.
Appendix~\ref{app:hessian} examines the relation between the rank of the velocity Hessian and the number of physical D.o.f.
Appendix~\ref{app:bd-iic} proves the rank relation underlying the constraint classification and the D.o.f.\ count in Section~\ref{sec:db}.
Appendix~\ref{sec:bd-example} illustrates the extended BD algorithm with a two-scalar model.

%% file: dirac.tex
\section[The BD algorithm for primary constraints with spatial derivatives]{The BD algorithm for primary constraints with spatial derivatives}
\label{sec:db}

\subsection{Primary constraints and multiplier equations}
\label{sec:bd-primary}

When primary constraints involve spatial derivatives of the fields, their Poisson brackets~(PBs) may contain spatial derivatives of the Dirac delta distribution.
Unless these terms cancel, the primary consistency conditions become PDEs for the Lagrange multipliers.
In this section, we derive the conditions for this cancellation and investigate how to proceed with the BD algorithm when the multiplier equations are PDEs.

\subsubsection[Action and total Hamiltonian]{Action and total Hamiltonian}
Consider a theory of $M+N$ fields in four-dimensional spacetime with the following action\footnote{We assume that a $3+1$ decomposition of spacetime has already been performed. Hereafter we suppress the common time argument $t$ of the phase-space variables and use $x,y,z$ to denote spatial coordinates.}
\begin{equation}
  \begin{aligned}
    S=\int dt\,d^3x\,\Big[&
      \tfrac12 G_{ab}(\phi,\psi,\partial_i\phi,\partial_i\psi)
      \dot\phi^a\dot\phi^b
      {}+A_a(\phi,\psi,\partial_i\phi,\partial_i\psi)\dot\phi^a\\
      &+\theta_A(\phi,\psi,\partial_i\phi,\partial_i\psi)\dot\psi^A
       -V(\phi,\psi,\partial_i\phi,\partial_i\psi)\Big].
  \end{aligned}
  \label{eq:bd-action}
\end{equation}
Here $\phi^a$ ($a=1,\ldots,M$) and $\psi^A$ ($A=1,\ldots,N$) denote the two sets of general fields, and $i=1,2,3$ is the spatial index.
In Eq.~\eqref{eq:bd-action}, the kinetic matrix $G_{ab}$ is the Hessian of the Lagrangian density with respect to the velocities $\dot\phi^a$, $A_a$ and $\theta_A$ are the coefficients of the terms linear in $\dot\phi^a$ and $\dot\psi^A$, respectively, and $V$ is the potential.
We assume that $G_{ab}$ has full rank, i.e., $\det G\ne 0$.
The momenta conjugate to $\phi^a$ and $\psi^A$ are
\begin{equation}
  \begin{aligned}
    p_a &= \frac{\partial\La}{\partial\dot\phi^a}=G_{ab}\dot\phi^b{}+A_a,\\
    \pi_A &= \frac{\partial\La}{\partial\dot\psi^A}=\theta_A(\phi,\psi,\partial_i\phi,\partial_i\psi).
  \end{aligned}
  \label{eq:bd-momenta}
\end{equation}
These two sets of canonical variables obey the fundamental PB relations
\begin{equation*}
  \begin{aligned}
    \{\phi^a(x),p_b(y)\}&=\delta^a_b\,\delta^{(3)}(x-y),\\
    \{\psi^A(x),\pi_B(y)\}&=\delta^A_B\,\delta^{(3)}(x-y),
  \end{aligned}
\end{equation*}
with all other PBs vanishing. Since $G_{ab}$ has full rank, Eq.~\eqref{eq:bd-momenta} uniquely determines all the velocities $\dot\phi^a=G^{ab}(p_b-A_b)$, where the inverse matrix $G^{ab}\equiv[G^{-1}]^{ab}$ satisfies $G^{ac}G_{cb}=\delta^a_b$.
The definitions of $\pi_A$, however, do not involve the corresponding velocities $\dot\psi^A$ and hence give $N$ primary constraints,
\begin{equation}
  \Co_A=\pi_A-\theta_A(\phi,\psi,\partial_i\phi,\partial_i\psi)\approx 0,
  \qquad (A=1,\ldots,N).
  \label{eq:bd-constraints}
\end{equation}
The Jacobian of the primary constraints with respect to the conjugate momenta,
$J_A{}^B=\partial\Co_A/\partial\pi_B=\delta_A^B$, clearly has full rank.
The $N$ primary constraints are therefore independent.

Performing a Legendre transformation of the Lagrangian in Eq.~\eqref{eq:bd-action}, we obtain the total Hamiltonian
\begin{equation}
  H_T=H_c+\int d^3x\,\lambda^A(x)\Co_A(x).
  \label{eq:bd-total}
\end{equation}
Here $H_c=\int d^3x\,(\tfrac12 G^{ab}(p_a-A_a)(p_b-A_b)+V)$ is the canonical Hamiltonian of the system,
and $\lambda^A$ are the Lagrange multipliers introduced for the primary constraints. The evolution of the fields $\psi^A$ follows directly from Hamilton's equations
\begin{equation}
  \dot\psi^A(x)=\{\psi^A(x),H_T\}=\lambda^A(x).
  \label{eq:bd-velocity}
\end{equation}
At this stage, the velocities $\dot\psi^A$ are arbitrary because the Lagrange multipliers $\lambda^A$ remain undetermined.
We use $\approx$ to denote weak equality and $\stackrel{!}{\approx}$ to indicate a condition to be imposed in the BD algorithm.
Requiring the primary constraints~\eqref{eq:bd-constraints} to be preserved in time yields the consistency conditions
\begin{equation}
  \begin{aligned}
    \dot{\Co}_A(x)&=\{\Co_A(x),H_T\}\\
                  &=\B_A(x)+\int d^3y\,\M_{AB}(x,y)\lambda^B(y)\mathrel{\stackrel{!}{\approx}} 0,
  \end{aligned}
  \label{eq:bd-preservation}
\end{equation}
where
\begin{equation}
  \B_A(x):=\{\Co_A(x),H_c\}=-\frac{\delta H_c}{\delta\psi^A(x)}{}-\{\theta_A(x),H_c\},
  \qquad
  \M_{AB}(x,y)\equiv\{\Co_A(x),\Co_B(y)\}.
  \label{eq:bd-source}
\end{equation}
Since $H_c$ is independent of $\pi_A$, only the dependence of $\theta_A$ on $\phi^a$ and $\partial_i\phi^a$ contributes to $\{\theta_A,H_c\}$.

\subsubsection[Spatial derivatives in the multiplier equations]{Spatial derivatives in the multiplier equations}

We focus on how spatial derivatives in the primary constraints affect the constraint structure of the system.
To this end, we write the Dirac matrix $\M_{AB}(x,y)$ explicitly as
\begin{equation}
  \begin{aligned}
    \M_{AB}(x,y)
      &=\{\Co_A(x),\Co_B(y)\}\\
      &=\int d^3z\left(
        \frac{\delta\Co_A(x)}{\delta\psi^C(z)}
        \frac{\delta\Co_B(y)}{\delta\pi_C(z)}
        -\frac{\delta\Co_A(x)}{\delta\pi_C(z)}
        \frac{\delta\Co_B(y)}{\delta\psi^C(z)}\right)\\
      &=\frac{\delta\theta_B(y)}{\delta\psi^A(x)}
        -\frac{\delta\theta_A(x)}{\delta\psi^B(y)}.
  \end{aligned}
  \label{eq:bd-brackets}
\end{equation}
For convenience, we define the following quantities
\begin{equation}
  P^i_{AB}=\frac{\partial\theta_A}{\partial(\partial_i\psi^B)},
  \qquad
  O_{AB}=\frac{\partial\theta_B}{\partial\psi^A}
         -\frac{\partial\theta_A}{\partial\psi^B},
  \qquad
  S^i_{AB}=2P^i_{(AB)}=P^i_{AB}+P^i_{BA}.
  \label{eq:bd-coefficients}
\end{equation}
Taking functional derivatives of $\theta_A$ gives
\begin{equation*}
  \begin{aligned}
    \frac{\delta\theta_A(x)}{\delta\psi^B(y)}
      &=\frac{\partial\theta_A}{\partial\psi^B}\delta^{(3)}(x-y)
        +P^i_{AB}(x)\partial_i^{(x)}\delta^{(3)}(x-y),\\
    \frac{\delta\theta_B(y)}{\delta\psi^A(x)}
      &=\frac{\partial\theta_B}{\partial\psi^A}\delta^{(3)}(x-y)
        +P^i_{BA}(y)\partial_i^{(y)}\delta^{(3)}(x-y)\\
      &=\frac{\partial\theta_B}{\partial\psi^A}\delta^{(3)}(x-y)
        +P^i_{BA}(x)\partial_i^{(y)}\delta^{(3)}(x-y)
        -\bigl(\partial_i^{(x)}P^i_{BA}(x)\bigr)\delta^{(3)}(x-y).
  \end{aligned}
\end{equation*}
We can thus expand Eq.~\eqref{eq:bd-brackets} as
\begin{equation}
  \begin{aligned}
    \M_{AB}(x,y)
       &=\frac{\delta\theta_B(y)}{\delta\psi^A(x)}
         -\frac{\delta\theta_A(x)}{\delta\psi^B(y)}\\
       &=O_{AB}(x)\delta^{(3)}(x-y)
         -\bigl[P^i_{AB}(x)+P^i_{BA}(x)\bigr]\partial_i^{(x)}\delta^{(3)}(x-y)\\
       &\quad -\bigl(\partial_i^{(x)}P^i_{BA}(x)\bigr)\delta^{(3)}(x-y)\\
       &=K_{AB}(x)\delta^{(3)}(x-y)
         -S^i_{AB}(x)\partial_i^{(x)}\delta^{(3)}(x-y),
  \end{aligned}
  \label{eq:bd-kernel}
\end{equation}
where we have defined $K_{AB}:=O_{AB}-\partial_iP^i_{BA}$.
Substituting this expression into Eq.~\eqref{eq:bd-preservation} and integrating over $y$, we obtain the multiplier equations
\begin{equation}
  K_{AB}\lambda^B-S^i_{AB}\partial_i\lambda^B\mathrel{\stackrel{!}{\approx}}-\B_A.
  \label{eq:bd-multiplier}
\end{equation}
Equation~\eqref{eq:bd-multiplier} shows that only the symmetric part of $P^i_{AB}$ contributes to spatial derivatives of the multipliers.

\subsection{Classification and solvability of the multiplier equations}
\label{sec:bd-solvability}

To proceed with the BD algorithm, we must determine whether the consistency conditions fix the multipliers and whether they yield secondary constraints.
Since Eq.~\eqref{eq:bd-multiplier} is algebraic in the multipliers when $S^i_{AB}=0$ and differential otherwise, we consider the two cases separately.

\subsubsection{Case I. Algebraic multiplier equations}

When $S^i_{AB}=0$, $K$ is a real antisymmetric matrix and Eq.~\eqref{eq:bd-multiplier} reduces to the algebraic system
\begin{equation}
  K_{AB}(x)\lambda^B(x)\mathrel{\smash[t]{\stackrel{!}{\approx}}}-\B_A(x).
  \label{eq:bd-algebraic}
\end{equation}

\subparagraph{IA) Full rank.}
If $\det K\ne 0$, $N$ must be even, and Eq.~\eqref{eq:bd-algebraic} uniquely determines all the multipliers,
\begin{equation*}
  \lambda^B(x)=-[K^{-1}]^{BA}(x)\B_A(x).
\end{equation*}
All primary constraints are then second class, and the consistency algorithm closes at this stage.

\subparagraph{IB) Rank deficiency.}
Let $\rankof K=r<N$ and denote the linearly independent left null vectors of $K$ by $l_{(\alpha)}$.
It follows that
\begin{equation*}
  l^A_{(\alpha)}(x)\B_A(x)\mathrel{\stackrel{!}{\approx}} 0,\qquad \alpha=1,\ldots,N-r.
\end{equation*}
If these conditions yield $N-r$ independent secondary constraints and the consistency conditions for all constraints uniquely determine the remaining $N-r$ multipliers, the system is purely second class.
This is the case for $f(\Q)$ gravity in the coincident gauge on the nondegenerate branch studied in Section~\ref{sec:coincident-dof}.
\enlargethispage{2pt}If further independent constraints arise, we impose their consistency conditions and repeat the procedure until the constraint chain closes. Some multipliers may remain arbitrary at closure.

\subsubsection{Case II. Differential multiplier equations}

If any component of $S^i_{AB}$ is nonzero, Eq.~\eqref{eq:bd-multiplier} gives an inhomogeneous system of first-order PDEs for the multipliers $\lambda^A$, with derivatives taken only with respect to the spatial coordinates.
Defining $\widehat{\M}_{AB}=K_{AB}-S^i_{AB}\partial_i$, we can write Eq.~\eqref{eq:bd-multiplier} as
\begin{equation}
  \boxed{\widehat{\M}(x,\partial_x)\lambda(x)\mathrel{\stackrel{!}{\approx}}-\B(x).}
  \label{eq:bd-differential}
\end{equation}
A natural approach is to solve Eq.~\eqref{eq:bd-differential} directly for all the Lagrange multipliers.
In Case~I, the multiplier equations form a system of linear algebraic equations.
Here, however, Eq.~\eqref{eq:bd-differential} constitutes a system of inhomogeneous linear PDEs, and the existence and uniqueness of its solutions may also depend on the spatial boundary conditions imposed on the multipliers.\footnote{Hamilton's equation~\eqref{eq:bd-velocity} gives $\lambda^A=\dot\psi^A$, so we can obtain the boundary conditions of the multipliers by differentiating those on $\psi^A$ with respect to time.
The appropriate boundary conditions on $\psi^A$ depend on the physical setting. For example, spatially flat cosmological models and black hole solutions may require different boundary conditions.
We therefore do not impose a single set of boundary conditions throughout the main text.
In what follows, we examine whether the multiplier equations admit solutions under the boundary conditions appropriate to each system.}
For given spatial boundary conditions, Eq.~\eqref{eq:bd-differential} may admit a unique solution, infinitely many solutions, or no solution at all.

Consider a set of initial data satisfying the primary constraints~\eqref{eq:bd-constraints}.
Here, the initial data refer to the values of the canonical variables $(\phi^a,p_a,\psi^A,\pi_A)$ on an initial hypersurface.
Since both $\widehat{\M}$ and $\B$ are determined by the canonical variables and their spatial derivatives, different choices of initial data generally lead to different multiplier equations.
We are thus led to two questions.
\begin{enumerate}
  \item Does Eq.~\eqref{eq:bd-differential} admit a solution for every set of initial data satisfying the primary constraints?
  \item If a solution exists, is it unique?
\end{enumerate}

According to Eq.~\eqref{eq:bd-velocity}, the Lagrange multipliers $\lambda^A=\dot\psi^A$ are the field velocities that cannot be determined from the definitions of the conjugate momenta.
If Eq.~\eqref{eq:bd-differential} admits no solution for a given set of initial data, no choice of these velocities can preserve all the primary constraints in time.
The requirement that Eq.~\eqref{eq:bd-differential} admit a solution may therefore impose further restrictions on the initial data and give rise to secondary constraints.

For given spatial boundary conditions, Eq.~\eqref{eq:bd-differential} admits a solution if and only if
\begin{equation*}
  -\B\in\operatorname{Ran}\widehat{\M}.
\end{equation*}
To identify the restrictions that this solvability condition imposes on the canonical variables, we follow the approach adopted in Case~IB.
There, we used the left null vectors of $K$ to eliminate the multipliers and obtain equations involving only the canonical variables.
In the present case, we must eliminate both the multipliers and their spatial derivatives.
To this end, we return to the primary consistency conditions~\eqref{eq:bd-preservation} and ask whether there exists a nontrivial function $l^A(x)$ satisfying
\begin{equation}
  \int d^3x\,l^A(x)\M_{AB}(x,y)=0.
  \label{eq:bd-left-mode}
\end{equation}
We call $l^A(x)$ a left zero mode of the Dirac matrix.
If such a left zero mode exists, multiplying both sides of Eq.~\eqref{eq:bd-preservation} by $l^A(x)$ and integrating over $x$ gives
\begin{equation*}
  \begin{aligned}
    \int d^3x\,l^A(x)\dot{\Co}_A(x)
      &=\int d^3x\,l^A(x)\B_A(x)\\
      &\quad+\int d^3y\,\lambda^B(y)
        \underbrace{\int d^3x\,l^A(x)\M_{AB}(x,y)}_{=0}\mathrel{\stackrel{!}{\approx}} 0.
  \end{aligned}
\end{equation*}
Thus, on the primary constraint surface, the time evolution of the combination of primary constraints selected by the left zero mode is independent of the choice of the Lagrange multipliers.
For each left zero mode, the primary consistency conditions therefore require
\begin{equation}
  \boxed{\int d^3x\,l^A(x)\B_A(x)\mathrel{\stackrel{!}{\approx}} 0.}
  \label{eq:bd-compatibility}
\end{equation}
We call Eq.~\eqref{eq:bd-compatibility} a compatibility condition for the multiplier equations.
For a general differential operator $\widehat{\M}$, the compatibility conditions obtained from its left zero modes are necessary conditions for the existence of a solution to Eq.~\eqref{eq:bd-differential}.
Since Eq.~\eqref{eq:bd-compatibility} contains no multipliers, it either holds automatically on the primary constraint surface or imposes a further restriction on the initial data.

We next consider the uniqueness of the solution to the multiplier equations.
Suppose that Eq.~\eqref{eq:bd-differential} admits a particular solution $\lambda_{\mathrm{part}}$ satisfying the prescribed spatial boundary conditions.
By the linearity of Eq.~\eqref{eq:bd-differential}, the difference between any two solutions satisfies the corresponding homogeneous equations.
The general solution for the multipliers can therefore be written as
\begin{equation*}
  \lambda=\lambda_{\mathrm{part}}+\lambda_{\mathrm{hom}},
    \qquad \widehat{\M}\lambda_{\mathrm{hom}}=0,
\end{equation*}
where $\lambda_{\mathrm{hom}}$ satisfies the corresponding homogeneous boundary conditions.
We call a nontrivial homogeneous solution satisfying these boundary conditions a right zero mode of the operator $\widehat{\M}$.

If the homogeneous equations admit only the trivial solution, i.e., $\lambda_{\mathrm{hom}}=0$, the solution to Eq.~\eqref{eq:bd-differential} is unique, and all the multipliers are uniquely determined by the canonical variables.
If the homogeneous equations admit nontrivial solutions, adding any admissible right zero mode to the particular solution yields another solution to Eq.~\eqref{eq:bd-differential}.
In this case, the primary consistency conditions cannot determine all the multipliers, and the components of the multipliers along the right zero modes remain arbitrary at this stage.

Thus, the left zero modes of $\widehat{\M}$ yield the compatibility conditions for the multiplier equations, while its right zero modes characterize the arbitrariness in their solutions.
We now distinguish three subcases according to whether the multiplier equations uniquely determine all the multipliers and whether the compatibility conditions give rise to secondary constraints.

\subparagraph{IIA) The multipliers are uniquely determined.}
If the matrix of differential operators $\widehat{\M}$ is invertible under the prescribed spatial boundary conditions, the corresponding homogeneous equations admit only the trivial solution, and there exists a unique Green function $G^{AB}(x,y)$ satisfying
\begin{equation}
  \widehat{\M}_{AB}(x,\partial_x)G^{BC}(x,y)=\delta_A^C\delta^{(3)}(x-y).
  \label{eq:bd-green}
\end{equation}
For homogeneous boundary conditions, all the multipliers are uniquely determined by
\begin{equation}
  \lambda^B(x)=-\int d^3y\,G^{BA}(x,y)\B_A(y).
  \label{eq:bd-unique}
\end{equation}
In this case, the primary consistency conditions impose no further restrictions on the initial data.
All primary constraints are second class, and the constraint chain closes at the primary stage.

\subparagraph{IIB) The compatibility conditions hold automatically.}
If $\widehat{\M}$ has nontrivial right zero modes and Eq.~\eqref{eq:bd-differential} admits a solution for every set of initial data satisfying the primary constraints, all the compatibility conditions hold automatically on the primary constraint surface, and no secondary constraints arise.

In this case, the primary consistency conditions determine only some combinations of the multipliers.
Since the constraint chain has already closed, the components of the multipliers along the right zero modes remain arbitrary.
Each independent right zero mode satisfying the prescribed boundary conditions corresponds to a first-class linear combination of the primary constraints.

\subparagraph{IIC) The compatibility conditions yield secondary constraints.}
If Eq.~\eqref{eq:bd-compatibility} does not hold automatically on the primary constraint surface, Eq.~\eqref{eq:bd-differential} admits no solution for initial data that violate the compatibility conditions.
To preserve the primary constraints in time, we must therefore impose further restrictions on the initial data.
Those restrictions that are independent of the existing constraints constitute secondary constraints.

Once the secondary constraints are satisfied and the multiplier equations are solvable, the arbitrariness in the multipliers is still characterized by the right zero modes of $\widehat{\M}$.
In contrast to Case~IIB, however, the constraint chain has yet to close.
We must therefore examine the consistency conditions for the secondary constraints to determine whether they fix any of the remaining multipliers and whether higher-order constraints arise.

The above discussion shows that, when the multipliers satisfy a system of PDEs, we must first determine whether the differential operator $\widehat{\M}$ is invertible.
If this operator has nontrivial zero modes, we must also find its left and right zero modes to determine the compatibility conditions for the multiplier equations and the arbitrariness in their solutions, respectively.
In a general field theory, however, the coefficient matrices $K_{AB}$ and $S^i_{AB}$ in Eq.~\eqref{eq:bd-differential} depend on the fields and their spatial derivatives and hence generally vary in space and time.
Finding the zero modes of a differential operator with variable coefficients can be quite difficult.

If the coefficient matrices $K_{AB}$ and $S^i_{AB}$ depend only on time, i.e.,
\begin{equation*}
  K_{AB}=K_{AB}(t),\qquad S^i_{AB}=S^i_{AB}(t),
\end{equation*}
the differential operator $\widehat{\M}$ is invariant under spatial translations.
In this case, a spatial Fourier transform reduces the system of PDEs to an independent system of linear algebraic equations for each momentum mode.
As in the conventional BD algorithm, we can then examine the rank and the left and right null vectors of the corresponding coefficient matrix to study the solvability of the multiplier equations and the constraint structure of the system.

Under what physical circumstances do the coefficient matrices of the multiplier equations have this property?

\subsubsection{Linear perturbations of spatially homogeneous backgrounds}
\label{sec:bd-linear-perturbations}

A physically important example is provided by linear perturbations about spatially homogeneous backgrounds.
Although the coefficient matrices of the multiplier equations in the full nonlinear theory generally depend on the spatial coordinates, we show below that, for linear perturbations about a spatially homogeneous background, the coefficient matrices of the PDEs governing the multiplier perturbations depend only on time.

As an example, consider a spatially flat Friedmann--Lema\^{i}tre--Robertson--Walker (FLRW) spacetime with background metric
\begin{equation}
  ds^2=-N^2(t)\,dt^2+a^2(t)\delta_{ij}\,dx^i dx^j.
  \label{eq:bd-flrw}
\end{equation}
Here $N(t)$ denotes the background lapse.
Consider general inhomogeneous field perturbations,
\begin{equation}
  \begin{aligned}
    \phi^a(t,\mathbf{x})&=\bar\phi^a(t)+\delta\phi^a(t,\mathbf{x}),\\
    \psi^A(t,\mathbf{x})&=\bar\psi^A(t)+\delta\psi^A(t,\mathbf{x}).
  \end{aligned}
  \label{eq:bd-field-perturbations}
\end{equation}
Spatial homogeneity implies that the background fields $\bar\phi^a(t)$ and $\bar\psi^A(t)$ depend only on time, while the field perturbations retain their general spacetime dependence.
Accordingly, we expand the quantities in the multiplier equations to first order,
\begin{equation}
  \begin{aligned}
    K_{AB}&=\bar K_{AB}(t)+\delta K_{AB}(t,\mathbf{x}),\\
    S^i_{AB}&=\bar S^i_{AB}(t)+\delta S^i_{AB}(t,\mathbf{x}),\\
    \lambda^A&=\bar\lambda^A(t)+\delta\lambda^A(t,\mathbf{x}),\\
    \B_A&=\bar{\B}_A(t)+\delta\B_A(t,\mathbf{x}).
  \end{aligned}
  \label{eq:bd-expansion}
\end{equation}
Since $\lambda^A=\dot\psi^A$, the background multipliers $\bar\lambda^A=\dot{\bar\psi}^A$ depend only on time, so $\partial_i\bar\lambda^A=0$.
Substituting Eq.~\eqref{eq:bd-expansion} into Eq.~\eqref{eq:bd-multiplier} gives, at zeroth order,
\begin{equation}
  \bar K_{AB}(t)\bar\lambda^B(t)\mathrel{\stackrel{!}{\approx}}-\bar{\B}_A(t).
  \label{eq:bd-background}
\end{equation}
Because $\partial_i\bar\lambda^B=0$, the perturbation $\delta S^i_{AB}$ enters only through the second-order term $\delta S^i_{AB}\partial_i\delta\lambda^B$.
The term $\delta K_{AB}\bar\lambda^B$ is already of first order.
Keeping all first-order terms, we obtain
\begin{equation}
  \bar K_{AB}(t)\delta\lambda^B(t,\mathbf{x})
  +\delta K_{AB}(t,\mathbf{x})\bar\lambda^B(t)
  -\bar S^i_{AB}(t)\partial_i\delta\lambda^B(t,\mathbf{x})
  \mathrel{\stackrel{!}{\approx}}-\delta\B_A(t,\mathbf{x}).
  \label{eq:bd-first-order}
\end{equation}
Defining $\delta\B_A^{\mathrm{eff}}\equiv\delta\B_A+\delta K_{AB}\bar\lambda^B$, we can write the first-order equations as
\begin{equation}
  \boxed{\bar K_{AB}(t)\delta\lambda^B-\bar S^i_{AB}(t)\partial_i\delta\lambda^B
    \mathrel{\stackrel{!}{\approx}}-\delta\B_A^{\mathrm{eff}}.}
  \label{eq:bd-effective}
\end{equation}
Equation~\eqref{eq:bd-effective} shows that, although the multiplier perturbations $\delta\lambda^A$ and the effective source $\delta\B_A^{\mathrm{eff}}$ retain their general spacetime dependence, the coefficient matrices of the differential operator acting on the multiplier perturbations depend only on time.
The spatial homogeneity of the background thus renders the differential operator in the linearized multiplier equations invariant under spatial translations.

The same property holds for linear perturbations about Minkowski spacetime and about spatially homogeneous but anisotropic Bianchi~I backgrounds.
More generally, if the primary constraint operator of a nonlinear theory is itself invariant under spatial translations, we can apply the same method directly without a perturbative expansion.

In the \hyperref[sec:bd-invariance]{next subsection}, we consider multiplier equations whose differential operators are invariant under spatial translations.
We further analyze the constraint structure and count the physical D.o.f.\ in momentum space for Cases~IIA, IIB, and IIC.

\subsection{Constraint analysis under spatial translation invariance}
\label{sec:bd-invariance}

In this subsection, we assume that the primary constraint operator $\widehat{\M}$ is invariant under spatial translations, i.e., $K_{AB}=K_{AB}(t)$ and $S^i_{AB}=S^i_{AB}(t)$.
Suppressing the common time argument $t$ for simplicity, we write Eq.~\eqref{eq:bd-multiplier} as
\begin{equation}
  K_{AB}\lambda^B(x)-S^i_{AB}\partial_i\lambda^B(x)\mathrel{\stackrel{!}{\approx}}-\B_A(x).
  \label{eq:bd-invariant}
\end{equation}
For the linear perturbations discussed in Section~\ref{sec:bd-linear-perturbations}, the quantities $K_{AB}$, $S^i_{AB}$, $\lambda^A$, and $\B_A$ in Eq.~\eqref{eq:bd-invariant} correspond to $\bar K_{AB}$, $\bar S^i_{AB}$, $\delta\lambda^A$, and $\delta\B_A^{\mathrm{eff}}$ in Eq.~\eqref{eq:bd-effective}, respectively.

Since Eq.~\eqref{eq:bd-invariant} contains spatial derivatives of the multipliers, the coefficient matrix of the multiplier equations in momentum space depends explicitly on the momentum $\mathbf{k}$, and its rank may vary from one momentum mode to another.
Consequently, even within the same theory, the primary consistency conditions may uniquely determine all the multipliers for some momentum modes while leaving some multipliers undetermined or even giving rise to secondary constraints for others.
Different momentum modes may thus have different constraint structures and different numbers of physical D.o.f.

\subsubsection{Multiplier equations in momentum space}

To investigate this possibility, we first transform Eq.~\eqref{eq:bd-invariant} into momentum space.
The spatial Fourier expansions of the multipliers and their spatial derivatives are
\begin{equation}
  \begin{aligned}
    \lambda^B(x)&=\int\frac{d^3k}{(2\pi)^3}\,
       e^{\mathrm{i}\mathbf{k}\cdot\mathbf{x}}\widetilde{\lambda}^B(k),\\
    \partial_i\lambda^B(x)&=\int\frac{d^3k}{(2\pi)^3}\,
       (\mathrm{i}k_i)e^{\mathrm{i}\mathbf{k}\cdot\mathbf{x}}\widetilde{\lambda}^B(k).
  \end{aligned}
  \label{eq:bd-fourier-lambda}
\end{equation}
Similarly, the Fourier expansion of $\B_A(x)$ reads
\begin{equation}
  \B_A(x)=\int\frac{d^3k}{(2\pi)^3}\,
     e^{\mathrm{i}\mathbf{k}\cdot\mathbf{x}}\widetilde{\B}_A(k).
  \label{eq:bd-fourier-source}
\end{equation}
Substituting Eqs.~\eqref{eq:bd-fourier-lambda} and~\eqref{eq:bd-fourier-source} into Eq.~\eqref{eq:bd-invariant}, we obtain
\begin{equation*}
  \begin{aligned}
    K_{AB}\int\frac{d^3k}{(2\pi)^3}\,
         e^{\mathrm{i}\mathbf{k}\cdot\mathbf{x}}\widetilde{\lambda}^B(k)
    &-2P^i_{(AB)}\int\frac{d^3k}{(2\pi)^3}\,
         (\mathrm{i}k_i)e^{\mathrm{i}\mathbf{k}\cdot\mathbf{x}}\widetilde{\lambda}^B(k)\\
    &\mathrel{\stackrel{!}{\approx}}-\int\frac{d^3k}{(2\pi)^3}\,
         e^{\mathrm{i}\mathbf{k}\cdot\mathbf{x}}\widetilde{\B}_A(k).
  \end{aligned}
\end{equation*}
Equating the Fourier coefficients gives
\begin{equation}
  \widetilde{\M}_{AB}(k)\widetilde{\lambda}^B(k)\mathrel{\stackrel{!}{\approx}}-\widetilde{\B}_A(k),
  \qquad
  \widetilde{\M}_{AB}(k)=K_{AB}-\mathrm{i}k_i S^i_{AB}.
  \label{eq:bd-symbol}
\end{equation}
Since $K_{AB}+K_{BA}=-\partial_i S^i_{AB}=0$ and $S^i_{AB}=S^i_{BA}$, we have
$\widetilde{\M}(k)^\dagger=-\widetilde{\M}(k)$.
The Hermitian conjugate of a left null vector therefore gives the corresponding right null vector.

Equation~\eqref{eq:bd-symbol} shows that the differential equations~\eqref{eq:bd-invariant} become purely algebraic in momentum space.
We now distinguish two cases in which the matrix $\widetilde{\M}_{AB}(k)$ has full rank for every Fourier mode $k$ and the case in which it is rank deficient at some momenta.

\subsubsection[Case IIA. Full-rank modes]{Case IIA. Full-rank modes}

If $\det\widetilde{\M}(k)\ne 0$ for all $k$, the inverse matrix $\widetilde{\M}^{-1}(k)$ exists and gives the unique solution of Eq.~\eqref{eq:bd-symbol},
\begin{equation*}
  \widetilde{\lambda}^B(k)=-[\widetilde{\M}^{-1}]^{BA}(k)\widetilde{\B}_A(k).
\end{equation*}
If the inverse transform yields multipliers satisfying the boundary conditions, substitution into Eq.~\eqref{eq:bd-fourier-lambda} gives
\begin{equation*}
  \lambda^B(x)\approx-\int d^3y\,G^{BA}(x-y)\B_A(y),
\end{equation*}
where
\begin{equation*}
  G^{BA}(x-y)=\int\frac{d^3k}{(2\pi)^3}\,
    e^{\mathrm{i}\mathbf{k}\cdot(\mathbf{x}-\mathbf{y})}
    [\widetilde{\M}^{-1}]^{BA}(k)
\end{equation*}
is the Green function in Eq.~\eqref{eq:bd-green}.
All the multipliers are then uniquely determined, no secondary constraints arise, and the system is purely second class.

\subsubsection[Compatibility conditions for rank-deficient modes]{Compatibility conditions for rank-deficient modes}

If $\widetilde{\M}$ is rank deficient at some momenta, we denote the set of singular momenta by
\begin{equation*}
  \Sigma_k=\bigl\{k\in\mathbb{R}^3\mid\det\widetilde{\M}(k)=0\bigr\}.
\end{equation*}
For $k\notin\Sigma_k$, the inverse matrix still determines the multipliers uniquely.
We now consider the equations on $\Sigma_k$.
Suppose that $\widetilde{\M}(k)$ has constant rank $r<N$ on $\Sigma_k$.
There must then exist $N-r$ linearly independent left null vectors $\widetilde{\ell}_{(\alpha)}$ satisfying
\begin{equation}
  \widetilde{\ell}_{(\alpha)}^A(k)\widetilde{\M}_{AB}(k)=0,
  \qquad k\in\Sigma_k,\qquad \alpha=1,\ldots,N-r.
  \label{eq:bd-left-vectors}
\end{equation}
Multiplying Eq.~\eqref{eq:bd-symbol} from the left by each $\widetilde{\ell}_{(\alpha)}$ eliminates the multiplier term and gives
\begin{equation}
  \widetilde{\ell}_{(\alpha)}^A(k)\widetilde{\B}_A(k)\mathrel{\stackrel{!}{\approx}} 0,
  \qquad k\in\Sigma_k.
  \label{eq:bd-mode-compatibility}
\end{equation}
For each fixed $k\in\Sigma_k$, Eq.~\eqref{eq:bd-symbol} admits a solution if and only if Eq.~\eqref{eq:bd-mode-compatibility} holds for every $\alpha$.

To express these conditions in position space, we assume that $\Sigma_k$ is a smooth surface.
Choose a local defining function $g(k)$ such that $g(k)=0$ and $\nabla_k g\ne 0$ on $\Sigma_k$.
Setting $\widetilde{\chi}_{(\alpha)}^A(k)=\delta(g(k))\widetilde{\ell}_{(\alpha)}^A(k)$, we have, in the distributional sense,\footnote{To ensure that the integral
\[
  \int d^3k\,\delta(g(k))\,f(k)
  =\int_{\Sigma_k}\frac{d^2\sigma}{|\nabla_k g|}\,f(k)
\]
is well defined for any test function $f$, we choose $g(k)$ so that its zero set coincides with that of $\det\widetilde{\M}(k)$ and the normal vector $\nabla_k g$ is nonzero everywhere on $\Sigma_k$.}
\begin{equation}
  \widetilde{\chi}_{(\alpha)}^A(k)\widetilde{\M}_{AB}(k)=0.
  \label{eq:bd-distribution}
\end{equation}
The corresponding compatibility conditions can be written as
\begin{equation}
  \widetilde{\chi}_{(\alpha)}^A(k)\widetilde{\B}_A(k)\mathrel{\stackrel{!}{\approx}} 0.
  \label{eq:bd-distribution-source}
\end{equation}
To express these conditions in spatial coordinates, we use the Fourier transforms
\begin{equation*}
  \widetilde{\B}_A(k)=\int d^3y\,e^{-\mathrm{i}\mathbf{k}\cdot\mathbf{y}}\B_A(y),
  \qquad
  \chi_{(\alpha)}^A(x)=\int\frac{d^3k}{(2\pi)^3}\,
    e^{\mathrm{i}\mathbf{k}\cdot\mathbf{x}}\widetilde{\chi}_{(\alpha)}^A(k).
\end{equation*}
Multiplying both sides of Eq.~\eqref{eq:bd-distribution-source} by $e^{\mathrm{i}\mathbf{k}\cdot\mathbf{x}}$ and integrating over $k$, we obtain
\begin{equation}
  \begin{aligned}
    \mathcal{I}_{(\alpha)}(x)
      &:=\int\frac{d^3k}{(2\pi)^3}\,
        e^{\mathrm{i}\mathbf{k}\cdot\mathbf{x}}
        \widetilde{\chi}_{(\alpha)}^A(k)\widetilde{\B}_A(k)\\
      &=\int d^3y\left[\int\frac{d^3k}{(2\pi)^3}\,
        e^{\mathrm{i}\mathbf{k}\cdot\mathbf{x}}e^{-\mathrm{i}\mathbf{k}\cdot\mathbf{y}}
        \widetilde{\chi}_{(\alpha)}^A(k)\right]\B_A(y)\\
      &=\int d^3y\,\chi_{(\alpha)}^A(x-y)\B_A(y)\mathrel{\stackrel{!}{\approx}} 0.
  \end{aligned}
  \label{eq:bd-convolution}
\end{equation}
Here the kernel is $\chi_{(\alpha)}^A(x-y)$, with Fourier transform $\widetilde{\chi}_{(\alpha)}^A(k)$.
Equation~\eqref{eq:bd-convolution} gives the compatibility conditions in position space under spatial translation invariance.
In fact, for any fixed spatial point $x$, the kernel $\chi_{(\alpha)}^A(x-y)$ is precisely a left zero mode of the Dirac matrix $\M_{AB}(y,z)$ in Eq.~\eqref{eq:bd-left-mode}. Under spatial translation invariance, the Dirac matrix has the Fourier representation
\begin{equation}
  \begin{aligned}
    \M_{AB}(y,z)&=\M_{AB}(y-z)\\
      &=\bigl(K_{AB}-S^i_{AB}\partial_i^{(y)}\bigr)\delta^{(3)}(y-z)\\
      &=\int\frac{d^3k}{(2\pi)^3}\,
        e^{\mathrm{i}\mathbf{k}\cdot(\mathbf{y}-\mathbf{z})}
        \bigl(K_{AB}-\mathrm{i}k_i S^i_{AB}\bigr)\\
      &=\int\frac{d^3k}{(2\pi)^3}\,
        e^{\mathrm{i}\mathbf{k}\cdot(\mathbf{y}-\mathbf{z})}\widetilde{\M}_{AB}(k).
  \end{aligned}
  \label{eq:bd-fourier-kernel}
\end{equation}
We can verify directly that
\begin{equation}
  \begin{aligned}
    &\int d^3y\,\chi_{(\alpha)}^A(x-y)\M_{AB}(y,z)\\
    &\quad=\int d^3y\int\frac{d^3k}{(2\pi)^3}\,
      e^{\mathrm{i}\mathbf{k}\cdot(\mathbf{x}-\mathbf{y})}
      \widetilde{\chi}_{(\alpha)}^A(k)
      \int\frac{d^3q}{(2\pi)^3}\,
      e^{\mathrm{i}\mathbf{q}\cdot(\mathbf{y}-\mathbf{z})}\widetilde{\M}_{AB}(q)\\
    &\quad=\int\frac{d^3k}{(2\pi)^3}\int\frac{d^3q}{(2\pi)^3}\,
      e^{\mathrm{i}(\mathbf{k}\cdot\mathbf{x}-\mathbf{q}\cdot\mathbf{z})}
      \widetilde{\chi}_{(\alpha)}^A(k)\widetilde{\M}_{AB}(q)
      \underbrace{\int d^3y\,e^{\mathrm{i}(\mathbf{q}-\mathbf{k})\cdot\mathbf{y}}}
                 _{(2\pi)^3\delta^{(3)}(q-k)}\\
    &\quad=\int\frac{d^3k}{(2\pi)^3}\,
      e^{\mathrm{i}\mathbf{k}\cdot(\mathbf{x}-\mathbf{z})}
      \underbrace{\widetilde{\chi}_{(\alpha)}^A(k)\widetilde{\M}_{AB}(k)}_{=0}\\
    &\quad=0.
  \end{aligned}
  \label{eq:bd-left-verification}
\end{equation}
Thus, by using the left null vectors of the matrix $\widetilde{\M}_{AB}(k)$ in momentum space, we can construct the left zero modes of the constraint operator in position space and obtain the explicit form of compatibility conditions of Eq.~\eqref{eq:bd-compatibility} under the assumption of spatial translation invariance.
We next distinguish two cases according to whether the conditions~\eqref{eq:bd-convolution} hold automatically.

\subsubsection[Case IIB. The compatibility conditions hold automatically]{Case IIB. The compatibility conditions hold automatically}

We denote the primary constraint surface by $\Gamma_1$ and use $\approx_1$ to denote weak equality on $\Gamma_1$.
If the compatibility conditions~\eqref{eq:bd-convolution} hold automatically on $\Gamma_1$ for every $\alpha$, i.e., $\mathcal{I}_{(\alpha)}\equiv_1 0$, no secondary constraints arise.
By using $\chi_{(\alpha)}^A$, we can construct the following combinations of primary constraints,
\begin{equation}
  \Psi_{(\alpha)}(x)=\int d^3y\,\chi_{(\alpha)}^A(x-y)\Co_A(y).
  \label{eq:bd-combinations}
\end{equation}
Their time evolution is given by
\begin{equation}
  \begin{aligned}
    \dot\Psi_{(\alpha)}(x)&=\partial_t\Psi_{(\alpha)}(x)+{}\{\Psi_{(\alpha)}(x),H_{c}\}+\int\mathrm{d^{3}}z\ \{\Psi_{(\alpha)}(x),\mathcal{C}_{B}(z)\}\lambda^{B}(z)\\
      &\mathrel{\approx_1}\int d^3y\,\chi_{(\alpha)}^A(x-y)\B_A(y)\\
      &\quad+\int d^3z\int d^3y\,\chi_{(\alpha)}^A(x-y)\M_{AB}(y,z)\lambda^B(z).
  \end{aligned}
  \label{eq:bd-combination-evolution}
\end{equation}
Since $\partial_t\Co_A=0$, only the kernel $\chi_{(\alpha)}^A$ in Eq.~\eqref{eq:bd-combinations} can depend explicitly on time. Hence $\partial_t\Psi_{(\alpha)}\approx_1 0$.
In Eq.~\eqref{eq:bd-combination-evolution}, terms involving PBs of $\chi_{(\alpha)}^A$ vanish on $\Gamma_1$ because they are proportional to the primary constraints.
The term involving $\B_A$ vanishes on $\Gamma_1$ by the compatibility conditions~\eqref{eq:bd-convolution}, and the term involving $\M_{AB}$ vanishes by Eq.~\eqref{eq:bd-left-verification}.
Thus the consistency conditions $\dot\Psi_{(\alpha)}(x)\approx_1 0$ hold automatically, and no further constraints arise.
For the PBs with the primary constraints, we similarly obtain
\begin{equation}
  \begin{aligned}
  \{\Psi_{(\alpha)}(x),\Co_B(z)\}
    &\mathrel{\approx_1}\int d^3y\,\chi_{(\alpha)}^A(x-y)\M_{AB}(y,z)=0,\\
  \{\Psi_{(\alpha)}(x),\Psi_{(\beta)}(z)\}
    &\mathrel{\approx_1}\int d^3y\,\chi^{B}_{(\beta)}(z-y)\{\Psi_{(\alpha)}(x),\Co_B(y)\}\mathrel{\approx_1} 0.
      \end{aligned}
  \label{eq:bd-combination-bracket}
\end{equation}
Since the consistency algorithm has now closed, the independent combinations in Eq.~\eqref{eq:bd-combinations} are first-class constraints.

We next find the general solution for the multipliers.
Let $v^A_{(\alpha)}(k)$ be a set of independent right null vectors of $\widetilde{\M}(k)$, so that
\begin{equation}
  \widetilde{\M}_{AB}(k)v^B_{(\alpha)}(k)=0,
  \qquad k\in\Sigma_k,\qquad \alpha=1,\ldots,N-r.
  \label{eq:bd-right-vectors}
\end{equation}
Following the construction of the left zero modes in
Eq.~\eqref{eq:bd-distribution}, we define
$\widetilde{\xi}_{(\alpha)}^A(k):=\delta(g(k))v_{(\alpha)}^A(k)$.
Since $\delta(g(k))$ is supported on $\Sigma_k$,
Eq.~\eqref{eq:bd-right-vectors} implies the distributional identity
\begin{equation}
  \widetilde{\M}_{AB}(k)\widetilde{\xi}_{(\alpha)}^B(k)=0,
  \qquad k\in\mathbb{R}^3.
  \label{eq:bd-right-distribution}
\end{equation}

On $\Gamma_1$, the compatibility conditions~\eqref{eq:bd-mode-compatibility}
hold automatically, so $\widetilde{\B}(k)$ lies in the range of
$\widetilde{\M}(k)$ for each $k$.
The Moore--Penrose pseudoinverse $\widetilde{\M}^{+}(k)$ therefore satisfies
$\widetilde{\M}\widetilde{\M}^{+}\widetilde{\B}=\widetilde{\B}$
and gives a particular solution of Eq.~\eqref{eq:bd-symbol},
\begin{equation}
  \widetilde{\lambda}_{\mathrm{part}}^A(k)
    =-[\widetilde{\M}^{+}(k)]^{AB}\widetilde{\B}_B(k).
  \label{eq:bd-particular}
\end{equation}
Subtracting the equation for $\widetilde{\lambda}_{\mathrm{part}}$
from Eq.~\eqref{eq:bd-symbol} gives
\begin{equation*}
  \widetilde{\M}_{AB}(k)
  \bigl[\widetilde{\lambda}^B(k)
       -\widetilde{\lambda}_{\mathrm{part}}^B(k)\bigr]=0.
\end{equation*}
For $k\notin\Sigma_k$, the matrix $\widetilde{\M}(k)$ is invertible,
so the multipliers are uniquely determined.
For $k\in\Sigma_k$, the $N-r$ right null vectors in
Eq.~\eqref{eq:bd-right-vectors} span the kernel of $\widetilde{\M}(k)$.

Expanding the homogeneous solution in terms of the right zero modes constructed in Eq.~\eqref{eq:bd-right-distribution}, we obtain the general solution as
\begin{equation}
  \widetilde{\lambda}^A(k)
    =\widetilde{\lambda}_{\mathrm{part}}^A(k)
     +\sum_{\alpha=1}^{N-r}
       \widetilde{\xi}_{(\alpha)}^A(k)C^{(\alpha)}(k),
  \label{eq:bd-general-fourier}
\end{equation}
where the $N-r$ amplitudes $C^{(\alpha)}(k)$ are arbitrary functions on $\Sigma_{k}$. Let $\widehat{\Xi}$ map the functions $C^{(\alpha)}$ to the
corresponding homogeneous solution in position space.
Taking the inverse Fourier transform of the second term in
Eq.~\eqref{eq:bd-general-fourier}, we obtain
\begin{equation}
  \begin{aligned}
    \lambda_{\mathrm{hom}}^A(x)
      =(\widehat{\Xi}C)^A(x)
      &=\sum_{\alpha=1}^{N-r}
        \int_{\mathbb{R}^3}\frac{d^3k}{(2\pi)^3}\,
        e^{\mathrm{i}\mathbf{k}\cdot\mathbf{x}}
        \widetilde{\xi}_{(\alpha)}^A(k)C^{(\alpha)}(k)\\
      &=\sum_{\alpha=1}^{N-r}
        \int_{\mathbb{R}^3}\frac{d^3k}{(2\pi)^3}\,
        e^{\mathrm{i}\mathbf{k}\cdot\mathbf{x}}
        \delta(g(k))v_{(\alpha)}^A(k)C^{(\alpha)}(k)\\
      &=\sum_{\alpha=1}^{N-r}
        \int_{\Sigma_k}\frac{d^2\sigma}{(2\pi)^3|\nabla_k g|}\,
        e^{\mathrm{i}\mathbf{k}\cdot\mathbf{x}}
        v_{(\alpha)}^A(k)C^{(\alpha)}(k).
  \end{aligned}
  \label{eq:bd-surface}
\end{equation}
By Eq.~\eqref{eq:bd-right-distribution}, each term in the sum is a
right zero mode of $\widehat{\M}$.
Allowing $\widehat{\Xi}C$ to range over all admissible right zero modes,
we obtain the general solution in position space,
\begin{equation}
  \lambda^A(x)=\lambda_{\mathrm{part}}^A(x)+(\widehat{\Xi}C)^A(x),
  \qquad \widehat{\M}\widehat{\Xi}=0.
  \label{eq:bd-general-position}
\end{equation}

Thus, only the components of the multipliers along admissible right
zero modes remain arbitrary. Which modes are admissible depends on
the function space and the boundary conditions.
For instance, if the multipliers are square integrable on $\mathbb{R}^3$,
a homogeneous solution whose Fourier transform is supported on the
measure-zero surface $\Sigma_k$ must vanish almost everywhere.
Under periodic boundary conditions, the integral in
Eq.~\eqref{eq:bd-surface} is replaced by a sum over the allowed singular
momenta. If $k=0$ is the only such momentum, the arbitrary functions
$C^{(\alpha)}$ depend only on time.

\subsubsection[Case IIC. The compatibility conditions yield secondary constraints]{Case IIC. The compatibility conditions yield secondary constraints}
\label{sec:bd-iic}

\paragraph{Secondary constraints and the decomposition of primary constraints}

Let $d=N-r$. Suppose that $a$ $(1\leq a\leq d)$ of the $d$ compatibility conditions~\eqref{eq:bd-convolution} are not automatically satisfied on the primary constraint surface $\Gamma_1$ and give rise to $a$ independent secondary constraints,
\begin{equation}
  \Phi_{(\bar\alpha)}(x)
  :=\mathcal I_{(\bar\alpha)}(x)
  =\int d^3y\,\chi^A_{(\bar\alpha)}(x-y)\B_A(y)\mathrel{\stackrel{!}{\approx}} 0,
  \qquad \bar\alpha=1,\ldots,a.
  \label{eq:bd-secondary}
\end{equation}
Together with the primary constraints $\Co_A$, they define $\Gamma_2$.
Similarly, we use $\approx_2$ to denote weak equality on $\Gamma_2$.

We use the index $\mathring{\alpha}$ to label the remaining $d-a$ compatibility conditions, which, as in Case~IIB, hold automatically on $\Gamma_1$,
\begin{equation}
  \mathcal I_{(\mathring{\alpha})}(x)
  =\int d^3y\,\chi^A_{(\mathring{\alpha})}(x-y)\B_A(y)\equiv_1 0,
  \qquad \mathring{\alpha}=1,\ldots,d-a.
  \label{eq:bd-automatic-compatibility}
\end{equation}

To make the implications of the primary consistency conditions explicit, we perform a change of basis among the primary constraints in position space,
\begin{equation}
  \begin{pmatrix}\Theta(x)\\ \Psi(x)\end{pmatrix}
  =\int d^3y\,
  \underbrace{\begin{pmatrix}E(x,y)\\ L(x,y)\end{pmatrix}}_{T(x,y)}
  \Co(y),
  \label{eq:bd-primary-basis}
\end{equation}
where
\begin{equation*}
  \boxed{L_{(\alpha)}{}^A(x,y):=\chi_{(\alpha)}^A(x-y).}
\end{equation*}
Thus, the $\Psi_{(\alpha)}$ are precisely the combinations of primary constraints introduced in Eq.~\eqref{eq:bd-combinations}.
We choose $E$ such that the transformation $T$ in Eq.~\eqref{eq:bd-primary-basis} is invertible.\footnote{In each real mode block, we choose the rows of $E$ to form a basis of the orthogonal complement of the row space of $L$, so that $EL^T=0$.}
Since the rows of $L$ span the left null space of $\M$, the PB matrix of the primary constraints in the new basis takes the block-diagonal form
\begin{equation*}
  T\M T^T\approx_1
  \begin{pmatrix}
    \Delta&0\\
    0&0
  \end{pmatrix},
  \qquad
  \Delta_{ij}:=\{\Theta_i,\Theta_j\}.
\end{equation*}
Here $i,j=1,\ldots,r$ label the constraints in the invertible block.
The invertibility of $T$ implies that $\Delta$ has the same rank as $\M$ and is therefore invertible.

Since $L\M=0$ by Eq.~\eqref{eq:bd-left-verification}, the time evolution of the $\Psi_{(\alpha)}$ is independent of the multipliers on $\Gamma_1$,
\begin{equation}
  \begin{aligned}
    \dot\Psi_{(\alpha)}(x)
    &\approx_1\int d^3y\,L_{(\alpha)}{}^A(x,y)\B_A(y)\\
    &=\mathcal I_{(\alpha)}(x).
  \end{aligned}
  \label{eq:bd-psi-evolution}
\end{equation}
Therefore, the consistency conditions for the $\Psi_{(\alpha)}$ are precisely the compatibility conditions in Eq.~\eqref{eq:bd-convolution}.
By Eqs.~\eqref{eq:bd-secondary} and~\eqref{eq:bd-automatic-compatibility}, the primary constraints naturally fall into three groups,
\begin{equation}
  \boxed{
    \Co_A(x)\rightarrow\begin{cases}
      \Theta_i(x), &i=1,\ldots,r,\\[4pt]
      \Psi_{(\bar\alpha)}(x), &\bar\alpha=1,\ldots,a,\\[4pt]
      \Psi_{(\mathring{\alpha})}(x), &\mathring{\alpha}=1,\ldots,d-a.
    \end{cases}
  }
  \label{eq:bd-primary-groups}
\end{equation}
The index ranges refer to each rank-deficient mode under consideration.

\paragraph{The total Hamiltonian and the general solution for the multipliers}

According to Eq.~\eqref{eq:bd-total}, the total Hamiltonian is given by
\begin{equation*}
  H_T=H_c+\int d^3x\,\lambda^A(x)\Co_A(x).
\end{equation*}
After the change of basis in Eq.~\eqref{eq:bd-primary-basis}, we introduce the new Lagrange multipliers $\mu^i$ and $C^{(\alpha)}$ associated with the primary constraints $\Theta_i$ and $\Psi_{(\alpha)}$, respectively.
The total Hamiltonian can then be rewritten as
\begin{equation}
  H_T=H_c
  +\int d^3x\,\mu^i(x)\Theta_i(x)
  +\int d^3x\,C^{(\alpha)}(x)\Psi_{(\alpha)}(x).
  \label{eq:bd-total-position-iic}
\end{equation}
Since the change of basis leaves the total Hamiltonian unchanged, we require
\begin{equation*}
  \begin{aligned}
    &\int d^3x\,\mu^i(x)\Theta_i(x)
    +\int d^3x\,C^{(\alpha)}(x)\Psi_{(\alpha)}(x)\\
    &\qquad=\int d^3y\,\lambda^A(y)\Co_A(y).
  \end{aligned}
\end{equation*}

Using Eq.~\eqref{eq:bd-primary-basis} and interchanging the order of integration, we obtain
\begin{equation*}
  \begin{aligned}
    \int d^3x\,\mu^i(x)\Theta_i(x)
    &=\int d^3x\,\mu^i(x)
      \int d^3y\,E_i{}^A(x,y)\Co_A(y)\\
    &=\int d^3y\left[
      \int d^3x\,\mu^i(x)E_i{}^A(x,y)
      \right]\Co_A(y).
  \end{aligned}
\end{equation*}
Similarly,
\begin{equation*}
  \begin{aligned}
    &\int d^3x\,C^{(\alpha)}(x)\Psi_{(\alpha)}(x)\\
    &\quad=\int d^3y\left[
      \int d^3x\,C^{(\alpha)}(x)L_{(\alpha)}{}^A(x,y)
      \right]\Co_A(y).
  \end{aligned}
\end{equation*}
Matching the coefficients of the independent primary constraints $\Co_A(y)$ and relabeling the integration variables, we find
\begin{equation}
  \boxed{\begin{aligned}
    \lambda^A(x)
    &=\int d^3y\,E_i{}^A(y,x)\mu^i(y)\\
    &\quad+\int d^3y\,L_{(\alpha)}{}^A(y,x)C^{(\alpha)}(y).
  \end{aligned}}
  \label{eq:bd-multiplier-kernels}
\end{equation}

Compared with Eq.~\eqref{eq:bd-primary-basis}, the discrete indices and the spatial arguments of the kernels are interchanged.
This defines the transpose of the corresponding integral operators\footnote{For brevity, from now on we omit the spatial integration sign and use matrix notation as shorthand.}:
\begin{equation}
  \begin{aligned}
    (E^T)^A{}_i(x,y)&=E_i{}^A(y,x),\\
    (L^T)^A{}_{(\alpha)}(x,y)&=L_{(\alpha)}{}^A(y,x).
  \end{aligned}
  \label{eq:bd-transpose-kernels}
\end{equation}
The relation between the original and the new multipliers therefore takes the compact form
\begin{equation}
  \lambda=E^T\mu+L^TC
  =T^T\begin{pmatrix}\mu\\C\end{pmatrix}.
  \label{eq:bd-multiplier-transpose}
\end{equation}

In the independent real mode basis introduced above, $T$ is invertible.
Suppressing the sums or integrals over the independent modes, we thus have
\begin{equation}
  \begin{aligned}
    \begin{pmatrix}\mu\\C\end{pmatrix}
    &=T^{-T}\lambda,\\[4pt]
    H_T&=H_c+\mu^i\Theta_i
      +C^{(\bar\alpha)}\Psi_{(\bar\alpha)}
      +C^{(\mathring{\alpha})}\Psi_{(\mathring{\alpha})}.
  \end{aligned}
  \label{eq:bd-total-recombined}
\end{equation}
The secondary constraints carry no independent multipliers in $H_T$.

We now determine the multipliers from the primary consistency conditions. Differentiating Eq.~\eqref{eq:bd-primary-basis} with respect to time and using Eq.~\eqref{eq:bd-preservation} and Eq.~\eqref{eq:bd-multiplier-transpose}, we obtain
\begin{equation*}
  \begin{aligned}
    \dot\Theta
    &\approx_1 E(\B+\M\lambda)\\
    &=E\B+E\M E^T\mu+E\M L^TC,\\
    \dot\Psi
    &\approx_1 L(\B+\M\lambda).
  \end{aligned}
\end{equation*}
Here the terms involving $\dot E$ and $\dot L$ vanish on $\Gamma_1$ because they are proportional to the primary constraints. Since $L\M=0$, the antisymmetry of $\M$ implies $\M L^T=0$.
Using $\Delta\approx_1 E\M E^T$ and Eqs.~\eqref{eq:bd-secondary}, \eqref{eq:bd-automatic-compatibility}, and~\eqref{eq:bd-psi-evolution}, we reduce the primary consistency conditions to
\begin{equation}
  \begin{aligned}
    \dot\Theta_i
    &\approx_1(E\B)_i+\Delta_{ij}\mu^j\mathrel{\stackrel{!}{\approx}}0,\\
    \dot\Psi_{(\bar\alpha)}
    &\approx_1\Phi_{(\bar\alpha)}\mathrel{\stackrel{!}{\approx}}0,\\
    \dot\Psi_{(\mathring{\alpha})}
    &\equiv_1 0.
  \end{aligned}
  \label{eq:bd-primary-evolution-iic}
\end{equation}
The first equation in~\eqref{eq:bd-primary-evolution-iic} uniquely determines the $r$ multipliers associated with the $\Theta_i$,
\begin{equation}
   \mu^i\approx_1-(\Delta^{-1})^{ij}
\{\Theta_j,H_c\}.
  \label{eq:bd-fixed-mu}
\end{equation}
The second equation yields the $a$ independent secondary constraints $\Phi_{(\bar\alpha)}$, restricting the initial data to $\Gamma_2$, whereas the third equation is automatically satisfied on $\Gamma_1$.

In particular, neither $C^{(\bar\alpha)}$ nor $C^{(\mathring{\alpha})}$ enters Eq.~\eqref{eq:bd-primary-evolution-iic}.
Thus, even when $a=d$, all $d$ admissible amplitudes $C^{(\alpha)}$ remain arbitrary at this stage.

We can now identify the particular and homogeneous solutions of the original multiplier equations.
On $\Gamma_2$, all the compatibility conditions are satisfied, i.e., $L\B\approx_2 0$.
It follows from Eq.~\eqref{eq:bd-primary-evolution-iic} that
\begin{equation*}
  \begin{aligned}
    T(\M E^T\mu+\B)
    &\approx_2\begin{pmatrix}
      \Delta\mu+E\B\\
      L\B
    \end{pmatrix}\\
    &\approx_2 0.
  \end{aligned}
\end{equation*}
The invertibility of $T$ then implies
\begin{equation}
  \M E^T\mu\approx_2-\B.
  \label{eq:bd-particular-check}
\end{equation}
Hence, $E^T\mu$ is a particular solution of the multiplier equations.
Moreover, since $EL^T=0$, this solution is orthogonal to $\ker\M$ and therefore coincides, mode by mode, with the Moore--Penrose solution in Eq.~\eqref{eq:bd-particular}. On the other hand,
\begin{equation}
  \M(L^TC)=0
  \label{eq:bd-homogeneous-check}
\end{equation}
for arbitrary admissible $C$.
Since the columns of $L^T$ span the right null space of $\M$ in each real mode block, $L^TC$ gives the general homogeneous solution.
Combining the two contributions, we obtain the general solution for the original multipliers on~$\Gamma_2$,
\begin{equation}
  \boxed{\begin{aligned}
    \lambda
    &=\underbrace{E^T\mu}_{\lambda_{\mathrm{part}}}
      +\underbrace{L^TC}_{\lambda_{\mathrm{hom}}},\\[4pt]
    \lambda^A(x)
    &=\lambda_{\mathrm{part}}^A(x)+(\widehat{\Xi}C)^A(x).
  \end{aligned}}
  \label{eq:bd-general-secondary}
\end{equation}
Thus, the arbitrary amplitudes appearing in the homogeneous solution of Eq.~\eqref{eq:bd-general-position} are precisely the multipliers associated with the primary constraints $\Psi_{(\alpha)}$.
Their determination requires us to examine the consistency conditions for the secondary constraints.

\paragraph{Consistency conditions for the secondary constraints}

We start from the total Hamiltonian~\eqref{eq:bd-total-recombined} in the new basis,
\begin{equation*}
  H_T=H_c+\mu^i\Theta_i
    +C^{(\bar\alpha)}\Psi_{(\bar\alpha)}
    +C^{(\mathring{\alpha})}\Psi_{(\mathring{\alpha})}.
\end{equation*}
The primary consistency conditions~\eqref{eq:bd-primary-evolution-iic} fix $\mu^i$ uniquely as in Eq.~\eqref{eq:bd-fixed-mu}.
Preserving the $\Psi_{(\bar\alpha)}$ in time yields $a$ independent secondary constraints $\Phi_{(\bar\alpha)}$, while the consistency conditions for the $\Psi_{(\mathring{\alpha})}$ hold automatically.
All $d$ multipliers $C^{(\alpha)}$ remain undetermined.

Requiring the $\Phi_{(\bar\alpha)}$ to be preserved under the evolution generated by $H_T$, we obtain
\begin{equation}
  \begin{aligned}
    \dot\Phi_{(\bar\alpha)}
      &=\partial_t\Phi_{(\bar\alpha)}+{}\{\Phi_{(\bar\alpha)},H_T\}\\
      &\approx_2\partial_t\Phi_{(\bar\alpha)}+{}\{\Phi_{(\bar\alpha)},H_c\}
        +\{\Phi_{(\bar\alpha)},\Theta_i\}\mu^i+\{\Phi_{(\bar\alpha)},\Psi_{(\beta)}\}C^{(\beta)}
        \mathrel{\stackrel{!}{\approx}}0.
  \end{aligned}
  \label{eq:bd-secondary-evolution}
\end{equation}
Terms involving PBs with the multipliers vanish on $\Gamma_2$ because they are proportional to primary constraints.
With $\mu^i$ fixed by Eq.~\eqref{eq:bd-fixed-mu}, the consistency conditions~\eqref{eq:bd-secondary-evolution} reduce to
\begin{equation}
  \boxed{\mathcal W_{\bar\alpha\beta}C^{(\beta)}
    \mathrel{\stackrel{!}{\approx}}-\Dc^{\mathrm{eff}}_{(\bar\alpha)}}\,,
  \label{eq:bd-residual}
\end{equation}
where
\begin{equation*}
  \begin{aligned}
    \mathcal W_{\bar\alpha\beta}
      &:=\{\Phi_{(\bar\alpha)},\Psi_{(\beta)}\},\\
    \Dc^{\mathrm{eff}}_{(\bar\alpha)}
      &:=\partial_t\Phi_{(\bar\alpha)}+{}\{\Phi_{(\bar\alpha)},H_c\}
        +\{\Phi_{(\bar\alpha)},\Theta_i\}\mu^i.
  \end{aligned}
\end{equation*}
Equation~\eqref{eq:bd-residual} may still contain spatial derivatives of $C$.
Using $\Psi=L\Co$ and Eq.~\eqref{eq:bd-general-secondary}, we obtain
\begin{equation*}
  \widehat{\mathcal W}C
    \approx_2\widehat{\mathcal Y}L^TC
    =\widehat{\mathcal Y}\widehat{\Xi}C,
    \qquad
    \mathcal Y_{(\bar\alpha)B}(x,z):=\{\Phi_{(\bar\alpha)}(x),\Co_B(z)\}.
\end{equation*}
If $\widehat{\mathcal Y}$ is invariant under spatial translations, the Fourier modes decouple.
Inserting the Fourier expansion~\eqref{eq:bd-surface} of $\widehat{\Xi}C$ into Eq.~\eqref{eq:bd-residual} and equating coefficients as in the derivation of Eq.~\eqref{eq:bd-symbol} gives an algebraic system for each $k\in\Sigma_k$,
\begin{equation}
  \widetilde{\mathcal W}_{\bar\alpha\beta}(k)C^{(\beta)}(k)
    \mathrel{\stackrel{!}{\approx}}-\widetilde{\Dc}^{\mathrm{eff}}_{(\bar\alpha)}(k),
  \qquad
  \widetilde{\mathcal W}_{\bar\alpha\beta}(k)
    =\widetilde{\mathcal Y}_{(\bar\alpha)B}(k)v^B_{(\beta)}(k).
  \label{eq:bd-residual-mode}
\end{equation}

\paragraph{Remaining multipliers and closure of the constraint chain}

Suppose $\mathcal W$ is an $a\times d$ matrix of rank $b$, with $0\le b\le a\le d$.
Whenever Eq.~\eqref{eq:bd-residual} is solvable, it fixes $b$ independent combinations of the $d$ remaining multipliers.

\subparagraph{IIC-1) Full row rank.}
If $b=a$, the secondary consistency conditions impose no further restrictions on the phase-space variables. The chain closes on $\Gamma_2$ and $d-a$ multipliers remain arbitrary. All multipliers are fixed if $a=d$.

\subparagraph{IIC-2) Automatic compatibility for \boldmath$b<a$.}
Let the rows of $U$ span the left kernel of $\mathcal W$, satisfying $U\mathcal W\approx_2 0$.
The $a-b$ compatibility conditions are
\begin{equation}
  U\Dc^{\mathrm{eff}}\mathrel{\stackrel{!}{\approx}} 0,
  \qquad \rankof U=a-b .
  \label{eq:bd-tertiary-test}
\end{equation}
If Eq.~\eqref{eq:bd-tertiary-test} holds identically on $\Gamma_2$, the chain closes and $d-b$ multipliers remain arbitrary.

\subparagraph{IIC-3) Tertiary constraints for \boldmath$b<a$.}
If Eq.~\eqref{eq:bd-tertiary-test} imposes new independent restrictions on $\Gamma_2$, these are tertiary constraints. We impose their consistency conditions on the resulting constraint surface and repeat the procedure until the chain closes.

\subsubsection[Classification of constraints and the physical D.o.f.\ count]{Classification of constraints and the physical D.o.f.\ count}
\label{sec:bd-count}

We consider an independent real mode or a block of real modes for which the constraint chain closes separately.
All dimensions and ranks refer to the same mode or block.
Let $N_{\mathrm I}$ and $N_{\mathrm{II}}$ denote the numbers of independent first-class and second-class constraints, respectively.

\subparagraph{Cases IIA and IIB. Closure at the primary stage.}
In Case~IIA, all $N$ primary constraints are second class, leaving $M+N/2$ physical D.o.f.
In Case~IIB, the $N-r$ independent combinations $\Psi_{(\alpha)}$ are first class and the remaining $r$ primary constraints are second class.
The number of physical D.o.f.\ is then $M+N-(N-r)-r/2=M+r/2$.

\subparagraph{Cases IIC-1 and IIC-2. Closure at the secondary stage.}
In both cases, the constraint chain closes on $\Gamma_2$. Equations~\eqref{eq:bd-fixed-mu} and~\eqref{eq:bd-residual} together determine $r+b$ independent combinations of the original multipliers $\lambda^A$.

To classify the constraints, we eliminate the $r$ second-class constraints $\Theta_i$ using the Dirac bracket $\{\, ,\,\}_*$.\footnote{The Dirac bracket
$\{F,G\}_*:=\{F,G\}-\{F,\Theta_i\}(\Delta^{-1})^{ij}\{\Theta_j,G\}$
induces the Poisson structure on $\Theta=0$. Since $\{F,\Theta_i\}_*=0$ identically, the $\Theta_i$ can be set to zero in this bracket.
If $F$ is first class in the reduced system, its representative in the original system is
$F'=F-\{F,\Theta_i\}(\Delta^{-1})^{ij}\Theta_j$.
Then $\{F',G\}\approx_2\{F,G\}_*$ for any $G$.}
Since $\{\Theta_i,\Psi_{(\alpha)}\}\approx_1 0$, the mixed bracket $\mathcal W$ is unchanged on $\Gamma_2$.
In the order $(\Psi,\Phi)$, the Dirac bracket matrix of the remaining constraints takes the form\footnote{One can prove the upper-left block of Eq.~\eqref{eq:bd-dirac-block} vanishes weakly by using Eq.~\eqref{eq:bd-combination-bracket}:
\[
  \{\Psi_{(\alpha)},\Psi_{(\beta)}\}_{*}=\underbrace{\{\Psi_{(\alpha)},\Psi_{(\beta)}\}}_{\approx_{1}0}-\underbrace{\{\Psi_{(\alpha)},\Theta_{i}\}}_{\approx_{1}0}(\Delta^{-1})^{ij}\underbrace{\{\Theta_{j},\Psi_{(\beta)}\}}_{\approx_{1}0}\approx_{1}0.
\]}

\begin{equation}
  \mathbb D_*\approx_2
  \begin{pmatrix}0&-\mathcal W^T\\ \mathcal W&\mathcal F\end{pmatrix},
  \qquad
  \mathcal W_{\bar\alpha\beta}\approx_2
    \{\Phi_{(\bar\alpha)},\Psi_{(\beta)}\}_*,
  \qquad
  \mathcal F_{\bar\alpha\bar\beta}:=
    \{\Phi_{(\bar\alpha)},\Phi_{(\bar\beta)}\}_* .
  \label{eq:bd-dirac-block}
\end{equation}
The rank of $\mathbb D_*$ determines the number of remaining second-class constraints. As shown in Appendix~\ref{app:bd-iic}, closure of the constraint chain on $\Gamma_2$ implies
\begin{equation}
  \rankof\mathbb D_*=2b.
  \label{eq:bd-dirac-rank}
\end{equation}

Since the constraint chain closes on $\Gamma_2$, the system has $N$ primary and $a$ secondary constraints. Including the $r$ second-class primary constraints $\Theta_i$ eliminated in constructing the Dirac bracket, we obtain

\begin{equation}
\begin{aligned}
N_{\mathrm{II}}
&=r+\operatorname{rank}\mathbb D_*\\
&=r+2b,\\[5pt]
N_{\mathrm I}
&=N+a-N_{\mathrm{II}}\\
&=\underbrace{(d-b)}_{\text{primary}}
+\underbrace{(a-b)}_{\text{secondary}}.
\end{aligned}
\label{eq:bd-classes}
\end{equation}

Here the $d-b$ independent right null vectors of $\mathcal W$ select the first-class primary combinations. The remaining $a-b$ first-class combinations arise from the secondary constraints, as shown in Appendix~\ref{app:bd-iic}.

With $M+N$ canonical pairs and $d=N-r$, the number of physical D.o.f.\ is
\begin{equation}
  \boxed{\begin{aligned}
    N_{\mathrm{DoF}}^{(2)}
      &=M+N-N_{\mathrm I}-\frac{N_{\mathrm{II}}}{2}\\[4pt]
      &=M+\frac r2-(a-b).
  \end{aligned}}
  \label{eq:bd-count-secondary}
\end{equation}
The physical D.o.f.\ count is therefore completely determined by the three integers $r$, $a$, and $b$ obtained from the consistency analysis.
In Case~IIC-1 ($b=a$), every secondary constraint pairs with a primary constraint.
The system is purely second class for $a=d$ and mixed for $a<d$.

In Case~IIC-2 ($b<a$), the $a-b$ unpaired secondary constraints admit first-class representatives. Each of these constraints removes one additional physical D.o.f.

\subparagraph{Case IIC-3. Closure at a higher stage.}
When tertiary constraints arise, we continue the BD algorithm until the constraint chain closes.
Let $n$ denote the total number of independent constraints beyond the primary stage and $R$ the rank of the PB matrix of all $N+n$ constraints on the final constraint surface.
We then have
\begin{equation*}
  N_{\mathrm I}=N+n-R,\qquad N_{\mathrm{II}}=R.
\end{equation*}
The general formula for the number of physical D.o.f.\ is
\begin{equation}
  \boxed{\begin{aligned}
    N_{\mathrm{DoF}}^{(\mathrm{gen})}
      &=M+N-(N+n-R)-\frac R2\\[4pt]
      &=M-n+\frac R2.
  \end{aligned}}
  \label{eq:bd-count-final}
\end{equation}
For $n=a$ and $R=r+2b$, Eq.~\eqref{eq:bd-count-final} reduces to Eq.~\eqref{eq:bd-count-secondary}.

The following table summarizes the results for all five cases.
\begin{equation}
  \renewcommand{\arraystretch}{1.45}
  \begin{array}{c|c|c|c}
    \text{Case}&N_{\mathrm I}&N_{\mathrm{II}}&N_{\mathrm{DoF}}\\ \hline
    \text{IIA}   &0       &N    &M+N/2\\
    \text{IIB}   &N-r     &r    &M+r/2\\
    \text{IIC-1} &d-a     &r+2a &M+r/2\\
    \text{IIC-2} &d+a-2b  &r+2b &M+r/2-(a-b)\\
    \text{IIC-3} &N+n-R   &R    &M-n+R/2
  \end{array}
  \label{eq:bd-count-paired}
\end{equation}

%% file: dof.tex
\section[Hamiltonian analysis and gauge fixing in \texorpdfstring{$f(\Q)$}{f(Q)} gravity]{Hamiltonian analysis and gauge fixing in \texorpdfstring{$f(\Q)$}{f(Q)} gravity}
\label{sec:hamiltonian-gauge}

\subsection[Hamiltonian analysis of the gauge-fixed action]{Hamiltonian analysis of the gauge-fixed action}
\label{sec:coincident-dof}

\subsubsection{ADM formulation}
The vacuum action of four-dimensional $f(\Q)$ gravity is \cite{fq171003116}
\begin{equation}
  S = \int d^4x\,\sqrt{-g}\,f(\Q),
  \label{eq:action}
\end{equation}
where we suppress the overall gravitational coupling and adopt the metric signature $(-,+,+,+)$.
With the nonmetricity tensor defined by $Q_{\alpha\mu\nu}\equiv\nabla_\alpha g_{\mu\nu}$, the nonmetricity scalar in Eq.~\eqref{eq:action} reads
\begin{equation}
  \Q = -\frac{1}{4} Q_{\alpha\mu\nu}Q^{\alpha\mu\nu}
       + \frac{1}{2} Q_{\alpha\mu\nu}Q^{\mu\nu\alpha}
       + \frac{1}{4} Q_{\alpha\mu}{}^\mu Q^{\alpha\nu}{}_\nu
       - \frac{1}{2} Q_{\alpha\mu}{}^\mu Q_\nu{}^{\nu\alpha}.
\end{equation}
The flat, torsion-free connection associated with $\nabla$ admits the local parametrization \cite{fq220201701}
\begin{equation}
  \Gamma^\rho{}_{\mu\nu}
  = \frac{\partial x^\rho}{\partial\xi^a}\,\partial_\mu\partial_\nu\xi^a ,
\end{equation}
with an invertible Jacobian $\partial_\mu\xi^a$.
One can therefore always choose local coordinates $x^a=\xi^a$ \cite{fq220201701}. In this coincident gauge, $\Gamma^\rho{}_{\mu\nu}=0$ and $Q_{\alpha\mu\nu}=\partial_\alpha g_{\mu\nu}$.
We refer to the formulation obtained by imposing the coincident gauge directly in the action as \emph{coincident $f(\Q)$ gravity}.

On a branch where $f''(\phi)\ne0$, the scalar--tensor representation of Eq.~\eqref{eq:action} is \cite{fq220412826}
\begin{equation}
  S = \int d^4x\,\sqrt{-g}\,\bigl[\varphi\Q - U(\varphi)\bigr],
  \label{eq:tensor-scalar-action}
\end{equation}
where $\varphi=f'(\phi)$ and $U(\varphi)=\phi f'(\phi)-f(\phi)$. Varying with respect to $\phi$ gives $f''(\phi)(\Q-\phi)=0$. On this branch $\phi=\Q$, and substitution into Eq.~\eqref{eq:tensor-scalar-action} recovers the original action.
To separate the curvature contribution, we use the identity \cite{fq220412826}
\begin{equation}
  \begin{aligned}
    \Q &= \mathcal R + \Dc_\mu\Delta^\mu,\\
    \Delta^\mu &\equiv Q^{\mu\nu}{}_\nu - Q_\nu{}^{\nu\mu},
  \end{aligned}
  \label{eq:qr}
\end{equation}
where $\mathcal R$ and $\Dc_\mu$ are the Ricci scalar and the Levi--Civita derivative of $g_{\mu\nu}$, respectively.
Inserting Eq.~\eqref{eq:qr} into Eq.~\eqref{eq:tensor-scalar-action} and integrating by parts yields the curvature--scalar Lagrangian density,
\begin{equation}
  \La = \sqrt{-g}\,\bigl[\varphi\mathcal{R} - \Delta^\mu\partial_\mu\varphi - U(\varphi)\bigr],
  \label{eq:curvature-action}
\end{equation}
where the total divergence $\partial_\mu(\sqrt{-g}\,\varphi\Delta^\mu)$ has been omitted.

For the physical D.o.f.\ count, we write the line element in ADM form \cite{ADM1962},
\begin{equation}
  ds^2 = -N^2 dt^2 + h_{ij}\bigl(dx^i + N^i dt\bigr)\bigl(dx^j + N^j dt\bigr),
\end{equation}
where $N>0$ is the lapse, $N^i$ the shift, and $h_{ij}$ the induced metric on the constant-$t$ hypersurfaces.
In terms of the future-directed unit normal $n^\mu = (1,-N^i)/N$ and its acceleration $a^\mu = n^\nu\Dc_\nu n^\mu$, the Gauss--Codazzi decomposition of $\mathcal{R}$ reads \cite{fq220412826}
\begin{equation}
  \mathcal{R} = {}^{(3)}\!\mathcal{R} + K_{ij}K^{ij} - K^2
                + 2\Dc_\mu\bigl(Kn^\mu - a^\mu\bigr),
\end{equation}
where ${}^{(3)}\!\mathcal{R}$ is the Ricci scalar of $h_{ij}$, and the extrinsic curvature is
\begin{equation}
  K_{ij} = \frac{1}{2N}\bigl(\dot{h}_{ij} - 2\Dc_{(i}N_{j)}\bigr).
\end{equation}
Here $K=h^{ij}K_{ij}$ and $\Dc_i$ is the Levi--Civita derivative of $h_{ij}$.

Integrating the divergence in the Gauss--Codazzi decomposition by parts, we obtain the coupling
$-\sqrt{-g}\,[\Delta^\mu+2(Kn^\mu-a^\mu)]\partial_\mu\varphi$.
To evaluate its temporal and spatial components, define
\begin{equation}
  \begin{aligned}
    F &\equiv \frac{\sqrt h}{N},\\
    J^i &\equiv h^{jk}\qty{\ids{^i_j_k}}-h^{ij}\qty{\ids{^k_j_k}},\\
    W^i &\equiv N^j\partial_j N^i-N^i\partial_j N^j ,
  \end{aligned}
\end{equation}
where $\qty{\ids{^i_j_k}}$ denotes the Levi--Civita connection of $h_{ij}$. In the coincident gauge, Eq.~\eqref{eq:qr} gives $\Delta^\mu=g^{\mu\nu}\partial_\nu\ln(-g)+\partial_\nu g^{\nu\mu}$. Substituting the ADM metric and using $a^\mu=(0,h^{ij}\partial_j\ln N)$, we find
\begin{equation}
  \begin{aligned}
    \Delta^0+2(Kn^0-a^0)&=-\frac{\partial_iN^i}{N^2},\\
    \Delta^i+2(Kn^i-a^i)&=-J^i+\frac{\dot N^i-W^i}{N^2}.
  \end{aligned}
\end{equation}
With $\sqrt{-g}=N\sqrt h$, the ADM Lagrangian density thus takes the form \cite{fq220412826}
\begin{equation}
  \begin{aligned}
    \La ={}& N\sqrt{h}\,\Bigl[\varphi\bigl({}^{(3)}\!\mathcal{R} + K_{ij}K^{ij} - K^2\bigr) - U(\varphi)\Bigr] \\
           & + \bigl(N\sqrt{h}\,J^i + F W^i\bigr)\partial_i\varphi
             + F\bigl[(\partial_i N^i)\dot{\varphi} - \dot{N}^i\partial_i\varphi\bigr],
  \end{aligned}
  \label{eq:adm}
\end{equation}
Here we have dropped a total divergence. The second spatial derivatives of $h_{ij}$ in the spatial Ricci scalar occur only in the velocity-independent part of $\La$. They do not enter the momentum definitions or the primary PBs, so the derivation of Eq.~\eqref{eq:bd-multiplier} still applies.

\subsubsection[Primary constraints and the cancellation of multiplier derivatives]{Primary constraints and the cancellation of multiplier derivatives}
In the notation of Section~\ref{sec:bd-primary}, the six independent components of $h_{ij}$ play the role of $\phi^a$, while the other five fields are $\psi^A=(N,N^i,\varphi)$. Expanding $K_{ij}K^{ij}-K^2$ in Eq.~\eqref{eq:adm} gives the terms quadratic and linear in $\dot h_{ij}$, with coefficients $G_{ab}$ and $A_a$ as in Eq.~\eqref{eq:bd-action}.
The momentum conjugate to $h_{ij}$ is
\begin{equation}
  \pi^{ij} = \frac{\partial\La}{\partial\dot{h}_{ij}}
           = \sqrt{h}\,\varphi\bigl(K^{ij} - K h^{ij}\bigr).
\end{equation}
With $\pi = h_{ij}\pi^{ij}$, we invert this relation on the branch $\varphi \ne 0$ to obtain the six spatial metric velocities \cite{fq220412826},
\begin{equation}
  \dot{h}_{ij} = 2\Dc_{(i}N_{j)}
    + \frac{2N}{\sqrt{h}\,\varphi}
      \bigl(\pi_{ij} - \tfrac{1}{2} h_{ij}\pi\bigr).
\end{equation}
The only nonzero block of the velocity Hessian is
\begin{equation}
  \frac{\partial\pi^{ij}}{\partial\dot h_{kl}}
  =\frac{\sqrt h\,\varphi}{2N}
    \bigl(h^{i(k}h^{l)j}-h^{ij}h^{kl}\bigr).
\end{equation}
The inverse velocity relation above shows that this block is nonsingular for $\varphi\ne0$. The Hessian of the scalar--tensor Lagrangian therefore has rank six. The relation between this rank-six Hessian and the rank-seven Hessian of the original metric formulation is discussed in Appendix~\ref{app:hessian}. Of the eleven momentum equations, the remaining five give independent primary constraints,
\begin{equation}
  \begin{aligned}
    \Co_N       &= \pi_N \approx 0, \\
    \Co_i       &= \pi_i + F\partial_i\varphi \approx 0, \\
    \Co_\varphi &= \pi_\varphi - F\partial_i N^i \approx 0.
  \end{aligned}
  \label{eq:primary}
\end{equation}
By Eq.~\eqref{eq:bd-velocity}, the multipliers in Eq.~\eqref{eq:bd-total} are $(\lambda_N,\lambda^i,\lambda_\varphi)=(\dot N,\dot N^i,\dot\varphi)$.
Eliminating $\dot{h}_{ij}$ via the Legendre transform gives $H_c=\int d^3x\,\mathcal H_c$, with
\begin{equation}
  \begin{aligned}
    \mathcal{H}_c ={}& \frac{N}{\sqrt{h}\,\varphi}
                       \Bigl(\pi^{ij}\pi_{ij} - \frac{1}{2}\pi^2\Bigr)
                       + 2\pi^{ij}\Dc_i N_j \\
                     & + N\sqrt{h}\,\bigl(U - \varphi\,{}^{(3)}\!\mathcal{R}\bigr)
                       - \bigl(N\sqrt{h}\,J^i + F W^i\bigr)\partial_i\varphi .
  \end{aligned}
  \label{eq:hc}
\end{equation}

The primary constraints contain spatial derivatives of $\varphi$ and $N^i$. To see whether spatial derivatives of the multipliers survive in the consistency conditions, we compare Eq.~\eqref{eq:primary} with Eq.~\eqref{eq:bd-constraints} and identify
\begin{equation}
  \begin{aligned}
    \theta_N&=0,\\
    \theta_i&=-F\partial_i\varphi,\\
    \theta_\varphi&=F\partial_iN^i .
  \end{aligned}
\end{equation}
The dependence on $h_{ij}$ enters through $F$, and none of these coefficients depends on $\pi^{ij}$. The only nonzero components of $P^j_{AB}$ in Eq.~\eqref{eq:bd-coefficients} are
\begin{equation}
  \begin{aligned}
    P_{i\varphi}{}^j&=-F\delta_i{}^j,\\
    P_{\varphi i}{}^j&=F\delta_i{}^j .
  \end{aligned}
  \label{eq:fq-gradient-coefficients}
\end{equation}
Thus $S^j_{AB}=P^j_{AB}+P^j_{BA}=0$, so all spatial derivatives of the multipliers cancel in Eq.~\eqref{eq:bd-multiplier}, irrespective of the rank of the primary constraint matrix.
We denote the pointwise matrix $K_{AB}$ in Eq.~\eqref{eq:bd-kernel} by $\M_{AB}(x)$ to distinguish it from the extrinsic curvature $K_{ij}$. Using $K_{AB}=O_{AB}+\partial_jP^j_{AB}$ and $\partial F/\partial N=-F/N$, we obtain the independent entries
\begin{equation}
  \begin{aligned}
    \M_{Ni}&=\frac FN\partial_i\varphi\equiv\alpha_i,\\
    \M_{N\varphi}&=-\frac FN\partial_iN^i\equiv-c,\\
    \M_{i\varphi}&=\partial_j P_{i\varphi}{}^j=-\partial_i F\equiv-\beta_i .
  \end{aligned}
\end{equation}
The first two entries reproduce the lapse brackets in Refs.~\cite{fq230806469,fq230802250}.
We can check the mixed shift--scalar entry directly at the level of distributions.
Smearing the scalar constraint with a smooth test function $\eta$ of compact spatial support gives
\begin{equation}
  \begin{aligned}
    \{\Co_i(x),\Co_\varphi[\eta]\}
    &= \int d^3y\,\eta(y)\,\bigl[F(y)\partial_{y^i}\delta^{(3)}(x-y)
                              + F(x)\partial_{x^i}\delta^{(3)}(x-y)\bigr] \\
    &= -\partial_i(F\eta) + F\partial_i\eta
     = -\eta\,\partial_i F .
  \end{aligned}
  \label{eq:smear}
\end{equation}
The derivatives of $\eta$ cancel for every such test function, so $\{\Co_i(x),\Co_\varphi(y)\} = -\partial_i F(x)\,\delta^{(3)}(x-y)$ as a distribution.
The full bracket kernel is $\{\Co_A(x),\Co_B(y)\}=\M_{AB}(x)\delta^{(3)}(x-y)$. In the ordering $(N,i,\varphi)$, the antisymmetric matrix is
\begin{equation}
  \M_{AB} = \begin{pmatrix}
    0 & \alpha_j & -c \\
    -\alpha_i & 0_{3\times 3} & -\beta_i \\
    c & \beta_j & 0
  \end{pmatrix}.
  \label{eq:fq-primary-matrix}
\end{equation}
Equation~\eqref{eq:bd-preservation} therefore reduces pointwise to
\begin{equation}
  \dot{\Co}_A = \B_A + \M_{AB}\lambda^B \mathrel{\stackrel{!}{\approx}} 0.
  \label{eq:primary-consistency}
\end{equation}

To determine the rank and the null direction of this matrix, define
\begin{equation}
  \chi^i=\epsilon^{ijk}\alpha_j\beta_k ,
  \label{eq:fq-null-direction}
\end{equation}
where $\epsilon^{ijk}$ is the antisymmetric symbol with $\epsilon^{123}=1$. For fixed, mutually distinct $i,j,k$ (no sum), the corresponding principal minor is
\begin{equation}
  \det\M_{(N,i,j,\varphi)}
    =(\alpha_i\beta_j-\alpha_j\beta_i)^2=(\chi^k)^2 .
  \label{eq:rank}
\end{equation}
Whenever the gradients of $\varphi$ and $F$ are linearly independent, $\chi\ne0$ and at least one such minor is nonzero. A $5\times5$ antisymmetric matrix has rank at most four, so $\rankof\M_{AB}=4$ on this branch. Since $\alpha_i\chi^i=\beta_i\chi^i=0$, the unique null vector up to normalization is $\chi^A=(0,\chi^i,0)$.
This is Case~IB of Section~\ref{sec:bd-solvability}, with $\chi^A$ playing the role of the left null vector $l^A_{(1)}$.
The primary consistency equations thus determine four independent combinations of the Lagrange multipliers, leaving only the component of $\dot N^i$ along $\chi^i$ undetermined.

\subsubsection[The secondary constraint and the D.o.f.\ count]{The secondary constraint and the D.o.f.\ count}
Because $\chi^A\M_{AB} = 0$, contracting Eq.~\eqref{eq:primary-consistency} with $\chi^A$ eliminates the multipliers and yields the secondary constraint $\Co_\chi \equiv \chi^i\B_i \approx 0$.
Since $\Co_i = \pi_i + F\partial_i\varphi$ and $H_c$ is independent of $\pi_N$ and $\pi_\varphi$, we find
\begin{equation}
  \B_i= -\frac{\delta H_c}{\delta N^i}
         + \frac{F}{2}h_{jk}\frac{\delta H_c}{\delta\pi^{jk}}\partial_i\varphi .
  \label{eq:shift-drift}
\end{equation}
As $\chi^i\partial_i\varphi = 0$, the contraction simplifies to $\Co_\chi = -\chi^i\,\delta H_c/\delta N^i$.
In Eq.~\eqref{eq:hc}, only $2\pi^{jk}\Dc_j N_k$ and $-F W^j\partial_j\varphi$ depend on the shift. Taking compactly supported variations of these two terms and integrating by parts yields
\begin{equation}
  \begin{aligned}
    \frac{\delta H_c}{\delta N^i}
    ={}& -2h_{ij}\Dc_k\pi^{jk}
         - F(\partial_i N^j)\partial_j\varphi
         + \partial_j\bigl(F N^j \partial_i\varphi\bigr) \\
       & + F(\partial_j N^j)\partial_i\varphi
         - \partial_i\bigl(F N^j \partial_j\varphi\bigr).
  \end{aligned}
  \label{eq:shift-variation}
\end{equation}
When the two total derivatives are expanded, the mixed second derivatives of $\varphi$ cancel.
Contracting with $-\chi^i$ eliminates all terms proportional to $\partial_i F$ or $\partial_i\varphi$ and leaves two equal contributions from the shift gradients, giving the secondary constraint
\begin{equation}
  \Co_\chi = 2\chi^i\bigl(h_{ij}\Dc_k\pi^{jk}
                          + F\,\partial_i N^j\,\partial_j\varphi\bigr) \approx 0,
  \label{eq:secondary}
\end{equation}
where $\Dc_k$ acts on $\pi^{jk}$ as a tensor density of weight one.

Since $\rankof\M_{AB} = 4$, Eq.~\eqref{eq:secondary} is the sole compatibility condition for the primary system~\eqref{eq:primary-consistency}.
Preservation of the secondary constraint requires
\begin{equation}
  \dot{\Co}_\chi(x)
  \approx \{\Co_\chi(x),H_c\}
    + \int d^3y\,\{\Co_\chi(x),\Co_A(y)\}\lambda^A(y)
  \mathrel{\stackrel{!}{\approx}} 0.
  \label{eq:closure}
\end{equation}
At fixed canonical data on the constraint surface, the difference $\delta\lambda^A$ between any two solutions of Eq.~\eqref{eq:primary-consistency} satisfies $\M_{AB}\delta\lambda^B = 0$ and therefore takes the form $\delta\lambda^A = u\chi^A$ for an arbitrary function $u$.
The corresponding change in Eq.~\eqref{eq:closure} is
\begin{equation}
  \begin{aligned}
    \delta\dot{\Co}_\chi(x)
    &\approx \int d^3y\,\{\Co_\chi(x),\Co_i(y)\}\,u(y)\chi^i(y)\\
    &\approx \{\Co_\chi(x),\Co_i[u\chi^i]\}.
  \end{aligned}
\end{equation}
In the second line, the bracket acting on $\chi^i$ gives terms proportional to primary constraints or their spatial derivatives, which vanish on the primary surface. The smeared constraint satisfies
\begin{equation*}
  \Co_i[u\chi^i]=\int d^3y\,u\chi^i\Co_i
               =\int d^3y\,u\chi^i\pi_i ,
\end{equation*}
since $\chi^i\partial_i\varphi=0$. To evaluate the bracket weakly, we keep the smearing fixed in the first integral until after taking the bracket.

Of the variables in Eq.~\eqref{eq:secondary}, only $N^i$ and $\pi^{jk}$ can change under a shift constraint with fixed smearing. The shift variation is $u\chi^i$, while the momentum variation $-\tfrac12 Fh^{jk}u\chi^i\partial_i\varphi$ vanishes. Hence
\begin{equation}
  \begin{aligned}
    \{\Co_\chi(x),\Co_i[u\chi^i]\}
    &\approx 2F\chi^i\partial_i(u\chi^j)\partial_j\varphi\\
    &=-2Fu\chi^i\chi^j\partial_i\partial_j\varphi
      =k_\chi(x)u(x),
  \end{aligned}
  \label{eq:k}
\end{equation}
where
\begin{equation}
  k_\chi\equiv-2F\chi^i\chi^j\partial_i\partial_j\varphi .
  \label{eq:k-definition}
\end{equation}
Here the derivative of $u$ drops out because $\partial_i(u\chi^j\partial_j\varphi)=0$. This cancellation follows from the null direction of the primary matrix. The condition $S^j_{AB}=0$ in Eq.~\eqref{eq:bd-multiplier} accounts only for the cancellation at the primary stage.
Wherever $k_\chi\ne0$, multiplication by $k_\chi$ is pointwise invertible. A unique change of the multipliers along $\chi^A$ then enforces Eq.~\eqref{eq:closure}, fixing the last multiplier and closing the constraint chain without a tertiary constraint.

The same condition, $k_\chi\ne0$, also determines the classification of the remaining constraints.
On the branch $\chi \ne 0$, the primary constraint matrix $\M_{AB}$ has rank four.
Relabeling the spatial axes if necessary, we work on a patch where $\chi^3 \ne 0$.
By Eq.~\eqref{eq:rank}, the principal minor associated with $\Co_N$, $\Co_1$, $\Co_2$, and $\Co_\varphi$ is $(\chi^3)^2 \ne 0$, so these four constraints are second class and can be eliminated via the Dirac bracket $\{\,\cdot\,,\,\cdot\,\}_*$.

Since $\chi^3\ne0$, replacing $\Co_3$ by $\chi^i\Co_i$ is an invertible change of primary constraints. After eliminating the four constraints above, the remaining pair is $\chi^i\Co_i$ and $\Co_\chi$.
The combination $\chi^i\Co_i$ commutes weakly with all primary constraints because $\chi^A\M_{AB}=0$. The Dirac-bracket correction to its bracket with $\Co_\chi$ therefore vanishes weakly, giving
\begin{equation}
  \{\Co_\chi(x),\Co_i[u\chi^i]\}_* \approx k_\chi(x)\,u(x).
\end{equation}
On a spatial patch where $k_\chi\ne0$, take both the domain and the target space to be pairs of smooth functions compactly supported in the patch. In the ordering $(\chi^i\Co_i,\Co_\chi)$, the remaining Dirac-bracket operator acts on the constraint surface as
\begin{equation}
  \begin{pmatrix} u \\ v \end{pmatrix}
  \longmapsto
  \begin{pmatrix}
    -k_\chi v \\
    k_\chi u + \{\Co_\chi,\Co_\chi[v]\}_*
  \end{pmatrix}.
\end{equation}
For any prescribed pair of smooth, compactly supported functions on the right-hand side, the first row determines $v$ uniquely wherever $k_\chi \ne 0$.
Because the eliminated primary block has a pointwise inverse, the self-bracket $\{\Co_\chi,\Co_\chi[v]\}_*$ is a local differential operator on $v$ and preserves compact support. The second row then determines $u$ uniquely in the same function space.
This operator is thus invertible, so all six constraints are independent and second class.

On the nonlinear branch $f''(\phi)\ne0$ with $\varphi\ne0$, the condition $k_\chi\ne0$ already implies $\chi\ne0$. These conditions hold on a nonempty, relatively open subset of the constraint surface. Indeed, take $h_{ij}=\delta_{ij}$, $\pi^{ij}=0$ and $N^i=0$ on a local patch. The secondary constraint~\eqref{eq:secondary} then vanishes identically, and the primary constraints~\eqref{eq:primary} fix the remaining momenta. Choose $F>0$ and $\varphi\ne0$ with $\varphi$ in the range of $f'$. At one point we can choose their gradients to be linearly independent and then choose the second derivatives of $\varphi$ so that $\chi^i\chi^j\partial_i\partial_j\varphi\ne0$. By continuity, $k_\chi$ remains nonzero on a sufficiently small compact neighborhood and under small $C^2$ variations of the data within the constraint surface.
On this subset, the six independent components of $h_{ij}$, the lapse $N$, the three shift components $N^i$, and the scalar $\varphi$, together with their conjugate momenta, form eleven canonical pairs per spatial point.
The six second-class constraints remove six phase-space dimensions, so the number of physical D.o.f.\ per spatial point is
\begin{equation}
  N_{\mathrm{DoF}} = \frac{2\times 11 - 6}{2} = 8.
  \label{eq:count}
\end{equation}
The same count follows from the constraint structure discussed in Section~\ref{sec:bd-count}. In the present algebraic system, the primary constraint matrix has rank $r=4$, and the single secondary constraint pairs with the remaining primary combination, giving $a=b=1$. With $M=6$, the counting formula~\eqref{eq:bd-count-secondary} therefore gives $N_{\mathrm{DoF}}=8$.
We give the explicit expressions for all five Lagrange multipliers on this branch in Section~\ref{sec:multipliers}.

The scalar representation requires $f''(\phi)\ne0$, and solving for the six spatial metric velocities requires $\varphi\ne0$.
If $f$ is linear with nonzero slope, Eq.~\eqref{eq:qr} instead gives general relativity with a possible cosmological constant.
Two further degeneracies can arise on a nonlinear branch.
If $\partial_i F$ and $\partial_i\varphi$ are linearly dependent, $\chi=0$ and $\rankof\M_{AB}\le2$ by Eq.~\eqref{eq:rank}.
If $\chi\ne0$ but $k_\chi=0$, the primary rank remains four, and Eq.~\eqref{eq:closure} is insensitive to the remaining multiplier.
One must then check whether this equation imposes a tertiary constraint.

\subsubsection[Explicit solutions for the five Lagrange multipliers]{Explicit solutions for the five Lagrange multipliers}
\label{sec:multipliers}

\begingroup
\begingroup
\addtolength{\abovedisplayskip}{-1.5pt}
\addtolength{\belowdisplayskip}{-1.5pt}
We return to the branch $k_\chi\ne0$ to determine $\dot N$, $\dot N^i$, and $\dot\varphi$ in terms of the canonical data.
Writing out Eq.~\eqref{eq:primary-consistency} on the constraint surface gives
\begin{equation}
  \alpha_i\lambda^i-c\lambda_\varphi=-\B_N,\qquad
  \alpha_i\lambda_N+\beta_i\lambda_\varphi=\B_i,\qquad
  c\lambda_N+\beta_i\lambda^i=-\B_\varphi .
  \label{eq:mult-rows}
\end{equation}
To evaluate the sources $\B_A=\{\Co_A,H_c\}$, we use
\begin{equation}
  \vartheta\equiv\frac12 h^{ij}\dot h_{ij}
  =\Dc_iN^i-\frac{N\pi}{2\sqrt h\,\varphi},
  \qquad \{F,H_c\}=F\vartheta .
\end{equation}
The lapse and scalar variations of Eq.~\eqref{eq:hc} give
$\B_N=-\delta H_c/\delta N$ and
$\B_\varphi=-\delta H_c/\delta\varphi-F\vartheta\,\partial_iN^i$.
Combining these with the shift variation in Eqs.~\eqref{eq:shift-drift} and~\eqref{eq:shift-variation}, we obtain
\begin{align}
  \B_N={}&-\frac{\pi^{ij}\pi_{ij}-\pi^2/2}{\sqrt h\,\varphi}
   +\sqrt h\bigl(\varphi\,{}^{(3)}\!\mathcal R-U+J^i\partial_i\varphi\bigr)
   -\frac{F}{N}W^i\partial_i\varphi, \label{eq:mult-BN}\\
  \B_i={}&2h_{ij}\Dc_k\pi^{jk}+2F(\partial_iN^j)\partial_j\varphi
   +\beta_iN^j\partial_j\varphi \notag\\
   &+\bigl[F(\vartheta-2\partial_jN^j)-N^j\beta_j\bigr]\partial_i\varphi,
   \label{eq:mult-Bi}\\
  \B_\varphi={}&N\left[\frac{\pi^{ij}\pi_{ij}-\pi^2/2}{\sqrt h\,\varphi^2}
   +\sqrt h\bigl({}^{(3)}\!\mathcal R-U'\bigr)\right]\notag\\
   &-\partial_i\bigl(N\sqrt h\,J^i+FW^i\bigr)-F\vartheta\,\partial_iN^i .
   \label{eq:mult-Bphi}
\end{align}
Here $U'=dU/d\varphi$.

On a patch where $\chi^3=\alpha_1\beta_2-\alpha_2\beta_1\ne0$, the first two shift rows of Eq.~\eqref{eq:mult-rows} yield
\begin{equation}
  \begin{pmatrix}\lambda_N\\ \lambda_\varphi\end{pmatrix}
  =\frac1{\chi^3}
  \begin{pmatrix}\beta_2&-\beta_1\\-\alpha_2&\alpha_1\end{pmatrix}
  \begin{pmatrix}\B_1\\ \B_2\end{pmatrix}.
  \label{eq:mult-scalars}
\end{equation}
The third shift row follows from $\chi^i\B_i=\Co_\chi\approx0$.
The lapse and scalar rows fix two projections of $\lambda^i$.
Choosing a particular solution with $\lambda^3_{\rm part}=0$, we find
\begin{equation}
  \begin{pmatrix}\lambda^1_{\rm part}\\ \lambda^2_{\rm part}\end{pmatrix}
  =\frac1{\chi^3}
  \begin{pmatrix}\beta_2&-\alpha_2\\-\beta_1&\alpha_1\end{pmatrix}
  \begin{pmatrix}-\B_N+c\lambda_\varphi\\-\B_\varphi-c\lambda_N\end{pmatrix},
  \qquad \lambda^i=\lambda^i_{\rm part}+u\chi^i .
  \label{eq:mult-shift}
\end{equation}
\endgroup

Substituting Eq.~\eqref{eq:mult-shift} into Eq.~\eqref{eq:closure} and using Eq.~\eqref{eq:k}, we obtain
\begin{equation}
  \begin{aligned}
    \dot{\Co}_\chi &\approx\mathcal R_\chi+k_\chi u\mathrel{\stackrel{!}{\approx}} 0,\\
    \mathcal R_\chi &\equiv\{\Co_\chi,H_c\}
      +\{\Co_\chi,\Co_N[\lambda_N]\}
      +\{\Co_\chi,\Co_i[\lambda^i_{\rm part}]\}
      +\{\Co_\chi,\Co_\varphi[\lambda_\varphi]\}.
  \end{aligned}
  \label{eq:mult-residual}
\end{equation}
We hold the smearing functions fixed when evaluating these brackets, since variations of the multipliers multiply primary constraints.
Although the primary multiplier equations belong to Case~IB, the remaining multiplier $u$ in Eq.~\eqref{eq:mult-residual} satisfies an equation of the same form as Eq.~\eqref{eq:bd-residual}. Here the remaining primary combination is $\chi^i\Co_i$ and the secondary constraint is $\Co_\chi$. For the particular solution in Eq.~\eqref{eq:mult-shift}, $\mathcal R_\chi$ is the effective source. The operator acting on $u$ reduces to pointwise multiplication by $k_\chi$ without any assumption of spatial translation invariance.

The canonical Hamiltonian leaves $N$, $N^i$ and $\varphi$ fixed, so
$\{\chi^i,H_c\}=2\vartheta\chi^i+F\epsilon^{ijk}\alpha_j\partial_k\vartheta$.
For the momentum divergence in Eq.~\eqref{eq:secondary}, we use
$\int d^3x\,2v^ih_{ij}\Dc_k\pi^{jk}=-\int d^3x\,\pi^{ij}\mathcal L_v h_{ij}$
for a compactly supported spatial vector $v^i$.
Its bracket with $H_c$ is thus the variation of $H_c$ under the spatial Lie derivatives of $h_{ij}$ and $\pi^{ij}$ alone.
To evaluate it, first vary all fields by their Lie derivatives, then subtract the variations of $N$, $N^i$ and $\varphi$.
After spatial integration, only the second derivatives of $v^i$ from $J^i$ and $W^i$ survive.
Their coefficients combine into $\sqrt{-g}\,g^{jk}=N\sqrt h\,h^{jk}-FN^jN^k$, where $g^{jk}$ denotes the spatial components of the inverse spacetime metric. The full variation is
\begin{equation}
  \delta_v H_c=\int d^3x\,\sqrt{-g}\,g^{jk}
  \left(\partial_k\varphi\,\partial_j\partial_i v^i
        -\partial_i\varphi\,\partial_j\partial_k v^i\right).
\end{equation}
Integrating by parts and using $\chi^i\partial_i\varphi=0$ gives
\begin{align}
 \{\Co_\chi,H_c\}={}&2\vartheta\Co_\chi
 \notag\\
 &+2F\epsilon^{ijk}\alpha_j(\partial_k\vartheta)
 \bigl[h_{il}\Dc_m\pi^{lm}+F(\partial_iN^l)\partial_l\varphi\bigr] \notag\\
 &+\chi^i\bigl[\partial_i\partial_j(\sqrt{-g}\,g^{jl}\partial_l\varphi)
       -\partial_j\partial_k(\sqrt{-g}\,g^{jk}\partial_i\varphi)\bigr]\notag\\
 &+\chi^i\bigl[\B_N\partial_iN+\B_j\partial_iN^j
                         +\partial_j(N^j\B_i)\bigr]\notag\\
 &+F\vartheta\chi^i\bigl[(\partial_iN^j)\partial_j\varphi
                      -N^j\partial_i\partial_j\varphi\bigr].
 \label{eq:mult-canonical}
\end{align}

For the remaining three brackets in Eq.~\eqref{eq:mult-residual}, we apply the product rule directly to Eq.~\eqref{eq:secondary}.
The lapse constraint changes $F$ by $-F\lambda_N/N$, while the scalar and shift constraints change $\pi^{jk}$ by $Fh^{jk}\lambda_\varphi\partial_lN^l/2$ and $-Fh^{jk}\lambda^l_{\rm part}\partial_l\varphi/2$, respectively.
Including the variations of $\chi^i$, $N^i$ and $\varphi$, we find
\begin{align}
 \{\Co_\chi,\Co_N[\lambda_N]\}
 &=-2\frac{\lambda_N}{N}\Co_\chi
   -2\frac{F\lambda_N}{N}\chi^i(\partial_iN^j)\partial_j\varphi \notag\\
 &\quad-2\epsilon^{ijk}\alpha_j\partial_k(F\lambda_N/N)
  \bigl[h_{il}\Dc_m\pi^{lm}+F(\partial_iN^l)\partial_l\varphi\bigr],
  \label{eq:mult-lapse-bracket}\\
 \{\Co_\chi,\Co_i[\lambda^i_{\rm part}]\}
 &=-\chi^i\Dc_i\bigl(F\lambda^l_{\rm part}\partial_l\varphi\bigr)
    +2F\chi^i(\partial_i\lambda^j_{\rm part})\partial_j\varphi ,
  \label{eq:mult-shift-bracket}\\
 \{\Co_\chi,\Co_\varphi[\lambda_\varphi]\}
 &=\chi^i\Dc_i\bigl(F\lambda_\varphi\partial_lN^l\bigr)
    +2F\chi^i(\partial_iN^j)\partial_j\lambda_\varphi \notag\\
 &\quad+\frac{2F}{N}\epsilon^{ijk}\beta_k(\partial_j\lambda_\varphi)
  \bigl[h_{il}\Dc_m\pi^{lm}+F(\partial_iN^l)\partial_l\varphi\bigr].
 \label{eq:mult-primary}
\end{align}
In the first terms of Eqs.~\eqref{eq:mult-shift-bracket} and~\eqref{eq:mult-primary}, $\Dc_i$ acts on scalar densities of weight one.
All multiplier derivatives in these expressions follow by differentiating Eqs.~\eqref{eq:mult-scalars} and~\eqref{eq:mult-shift}.

For $k_\chi\ne0$, Eq.~\eqref{eq:mult-residual} fixes $u=-\mathcal R_\chi/k_\chi$.
The five multipliers are therefore
\begin{equation}
 \begin{aligned}
  \lambda_N&=\frac{\beta_2\B_1-\beta_1\B_2}{\chi^3},&
  \lambda_\varphi&=\frac{\alpha_1\B_2-\alpha_2\B_1}{\chi^3},\\
  \lambda^1&=\lambda^1_{\rm part}-\chi^1\frac{\mathcal R_\chi}{k_\chi},&
  \lambda^2&=\lambda^2_{\rm part}-\chi^2\frac{\mathcal R_\chi}{k_\chi},\\
  \lambda^3&=-\chi^3\frac{\mathcal R_\chi}{k_\chi}.
 \end{aligned}
 \label{eq:mult-final}
\end{equation}
These expressions determine the multipliers from the canonical fields and their spatial derivatives without solving any differential equation for an unknown multiplier.
\par
\endgroup

%% file: gauge-fixing.tex
\subsection[Relation to the covariant theory]{Relation to the covariant theory}
\label{sec:gauge-fixing}

\begingroup
The preceding analysis establishes that coincident $f(\Q)$ gravity possesses eight physical D.o.f.\ per spatial point on the nondegenerate branch specified above (Eq.~\eqref{eq:count}). Our ultimate interest, however, lies in the physical D.o.f.\ of covariant $f(\Q)$ gravity. Can the result obtained in the coincident gauge be directly extended to the covariant theory?

The connection depends on second derivatives of the four fields $\xi^a$, which complicates a direct Hamiltonian analysis of covariant $f(\Q)$ gravity. This difficulty has motivated the common practice of imposing the coincident gauge in the action before applying the BD algorithm \cite{fq220412826,fq261222079}. The validity of this procedure hinges on whether the gauge-fixed action preserves the physical content of the original theory.

\subsubsection[Gauge fixing in phase space and in the action]{Gauge fixing in phase space and in the action}
\label{sec:gf-phase-space}

Suppose we first apply the BD algorithm to the original action and determine the full constraint surface. An admissible gauge fixing selects representatives of the gauge orbits on this surface~\cite{Henneaux1992}. Let $s$ independent equal-time conditions be compatible with the evolution and pair with $s$ first-class constraints through an invertible bracket operator. Each first-class constraint so fixed becomes part of a second-class pair. In the notation of Eq.~\eqref{eq:bd-count-final}, the number of physical D.o.f.\ is unchanged,
\begin{equation}
  N_{\mathrm{DoF}}^{\mathrm{gf}}
  = M+N-(N_{\mathrm I}-s)-\frac{N_{\mathrm{II}}+2s}{2}
  = N_{\mathrm{DoF}} .
  \label{eq:gf-count}
\end{equation}

In practice, we often reverse the order of these operations to simplify the Hamiltonian analysis. We first impose the gauge conditions in the action and then run the BD algorithm. Do the two procedures lead to the same reduced phase space?

Solving a gauge condition for a field and substituting it into the action removes the independent variation of that field \cite{Motohashi2016Gauge}. If the remaining equations fail to recover a restriction on the initial data, the BD algorithm can miss an entire constraint chain. Even a correct analysis of the resulting action can then give the wrong count for the original theory.

\subsubsection{Loss and recovery of Gauss's law in Maxwell theory}
\label{sec:gf-action}

Consider source-free Maxwell theory with $\La=-F_{\mu\nu}F^{\mu\nu}/4$, where $F_{\mu\nu}=\partial_\mu A_\nu-\partial_\nu A_\mu$. The spatial momenta are $\pi^i=\dot A^i-\partial^i A_0=E^i$. The absence of $\dot A_0$ from $\La$ gives the primary constraint $\pi^0\approx0$. After a spatial integration by parts, $A_0$ enters the canonical Hamiltonian density through $-A_0\partial_i\pi^i$. The consistency condition for $\pi^0$ thus yields the secondary constraint
\begin{equation}
  \dot\pi^0=\{\pi^0,H_T\}=\partial_i\pi^i\stackrel{!}{\approx}0 .
  \label{eq:gf-gauss}
\end{equation}
This is Gauss's law. It constrains the longitudinal electric field on the initial hypersurface. Both constraints are first class, leaving $(2\times4-2\times2)/2=2$ physical D.o.f.\ per spatial point.

The two first-class constraints enter a single gauge generator,
\begin{equation}
  G[\Lambda]=\int d^3x\,\bigl(\dot\Lambda\,\pi^0-\Lambda\,\partial_i\pi^i\bigr),
  \qquad
  \delta_\Lambda A_0=\dot\Lambda,\quad
  \delta_\Lambda A_i=\partial_i\Lambda .
  \label{eq:gf-generator}
\end{equation}
At a given time, $\Lambda$ and $\dot\Lambda$ can be specified independently. They change the longitudinal part of $A_i$ and the temporal component $A_0$, respectively. One gauge function thus gives rise to two equal-time gauge directions. A complete gauge fixing on the constraint surface corresponds to $s=2$ in Eq.~\eqref{eq:gf-count}.

\paragraph{Eliminating the temporal component.}
Substituting the temporal gauge condition $A_0=0$ directly into the action gives
\begin{equation}
  \La_{\mathrm{temp}}=\frac12\dot A_i\dot A^i-\frac14 F_{ij}F^{ij}.
  \label{eq:gf-temporal}
\end{equation}
Eliminating $A_0$ removes its conjugate momentum and hence the primary constraint $\pi^0\approx0$. The consistency condition that generated Gauss's law in Eq.~\eqref{eq:gf-gauss} disappears with it. The velocity Hessian of Eq.~\eqref{eq:gf-temporal} is the identity, so the BD algorithm finds no constraints and gives three canonical pairs.

Taking the divergence of the remaining field equations gives only
\begin{equation}
  \partial_t(\partial_i E^i)=0
  \quad\Longrightarrow\quad
  \partial_i E^i=C(\mathbf x).
  \label{eq:gf-gauss-propagation}
\end{equation}
For example, $A_i=t\,\partial_i u(\mathbf x)$ solves the reduced equations for any smooth function $u$ of compact support, yet $C(\mathbf x)=\partial_i\partial^i u$ is generically nonzero. Since the electric field is gauge invariant, no residual gauge transformation can remove this violation of Gauss's law.

\paragraph{Imposing the temporal condition with one multiplier.}
We now retain $A_0$ and impose $A_0=0$ with one auxiliary multiplier $\lambda$,
\begin{equation}
  \La=-\frac14 F_{\mu\nu}F^{\mu\nu}+\lambda A_0 .
  \label{eq:gf-single}
\end{equation}
The primary constraints are $\pi^0\approx0$ and $\pi_\lambda\approx0$. The total Hamiltonian density is
\begin{equation}
  \mathcal H_T=\frac12\pi_i\pi^i+\frac14 F_{ij}F^{ij}
  - A_0(\partial_i\pi^i+\lambda)+u_0\pi^0+u_\lambda\pi_\lambda .
  \label{eq:gf-single-hamiltonian}
\end{equation}
In the Hamiltonian formulation, $\lambda$ is a configuration variable with its own conjugate momentum, while $u_\lambda$ is the multiplier associated with the primary constraint $\pi_\lambda\approx0$.
Preserving the primary constraints gives
\begin{equation}
  \dot\pi^0=\partial_i\pi^i+\lambda\stackrel{!}{\approx}0,\qquad
  \dot\pi_\lambda=A_0\stackrel{!}{\approx}0 .
  \label{eq:gf-single-secondary}
\end{equation}
Preservation of $A_0\approx0$ fixes $u_0\approx0$. Since $\dot\pi^i=\partial_j F^{ji}$, antisymmetry of $F^{ji}$ gives $\partial_i\dot\pi^i=0$. The other consistency condition thus fixes $u_\lambda=\dot\lambda\approx0$ and the chain closes. The four constraints form two second-class pairs, $(A_0,\pi^0)$ and $(\partial_i\pi^i+\lambda,\pi_\lambda)$. The count is $(2\times5-4)/2=3$, just as for direct substitution.

The reason for this agreement is that the $A_0$ equation now determines the auxiliary field. Combining Eqs.~\eqref{eq:gf-gauss-propagation} and~\eqref{eq:gf-single-secondary} gives
\begin{equation}
  \lambda(t,\mathbf x)=-\partial_i\pi^i(t,\mathbf x)=-C(\mathbf x).
  \label{eq:gf-single-C}
\end{equation}
The arbitrary function in Eq.~\eqref{eq:gf-gauss-propagation} reappears, up to a sign, as the initial value of $\lambda$. The consistency condition fixes $\dot\lambda$ and leaves this initial value, and hence the initial longitudinal electric field, unrestricted.

\paragraph{Imposing the temporal and Coulomb conditions.}
In the original Maxwell theory, Eq.~\eqref{eq:gf-generator} shows that $A_0=0$ leaves a residual gauge freedom parametrized by $\Lambda(\mathbf x)$. Gauss's law in this gauge gives $\partial_i\dot A^i=0$. We can therefore impose the Coulomb condition $\partial_i A^i=0$ on one slice by solving $\partial_i\partial^i\Lambda=-\partial_i A^i$, and it will hold at all times. We assume smooth fields on $\mathbb R^3$ with sufficient falloff for the spatial Poisson equation to have a unique solution vanishing at infinity.

We now impose both conditions in the action using two auxiliary fields,
\begin{equation}
  \La=-\frac14 F_{\mu\nu}F^{\mu\nu}+\lambda A_0+\mu\,\partial_i A^i .
  \label{eq:gf-maxwell}
\end{equation}
The consistency conditions for the three primary constraints $\pi^0\approx0$, $\pi_\lambda\approx0$ and $\pi_\mu\approx0$ yield, respectively,
\begin{equation}
  \partial_i\pi^i+\lambda\approx0,\qquad A_0\approx0,\qquad
  \partial_i A^i\approx0 .
  \label{eq:gf-maxwell-secondary}
\end{equation}
The crucial step is to preserve the Coulomb condition,
\begin{equation}
  \partial_i\dot A^i=\partial_i\pi^i+\partial_i\partial^i A_0
  \stackrel{!}{\approx}0 .
  \label{eq:gf-coulomb}
\end{equation}
Since $A_0\approx0$, this condition recovers Gauss's law and hence fixes $\lambda\approx0$. Preservation of Gauss's law requires $\partial_i\dot\pi^i=-\partial_i\partial^i\mu\approx0$, so $\mu\approx0$ under the stated boundary conditions.

The final constraints form four second-class pairs,
\begin{equation}
  (A_0,\pi^0),\qquad
  (\partial_i A^i,\partial_j\pi^j),\qquad
  (\lambda,\pi_\lambda),\qquad
  (\mu,\pi_\mu).
  \label{eq:gf-maxwell-pairs}
\end{equation}
The bracket of the second pair is $-\partial_i\partial^i\delta^3(\mathbf x-\mathbf y)$. Its invertibility follows from the same boundary conditions. The six canonical pairs and eight second-class constraints give
\begin{equation}
  N_{\mathrm{DoF}}=\frac{2\times6-8}{2}=2 .
  \label{eq:gf-maxwell-count}
\end{equation}
The two transverse polarizations remain. Table~\ref{tab:gf-maxwell} compares the four counts.

\begin{table}[htb]
  \centering
  \caption{Maxwell theory with and without gauge conditions in the action. The initial number of canonical pairs includes the auxiliary fields.}
  \label{tab:gf-maxwell}
  \vspace{.6em}
  \small
  \renewcommand{\arraystretch}{1.15}
  \begin{tabular*}{\linewidth}{@{\extracolsep{\fill}}lcccc@{}}
    \hline\hline
    Action & Canonical pairs & $N_{\mathrm I}$ & $N_{\mathrm{II}}$ & $N_{\mathrm{DoF}}$\\
    \hline
    Original Maxwell action & 4 & 2 & 0 & 2\\
    Direct substitution of $A_0=0$ & 3 & 0 & 0 & 3\\
    One multiplier, $\lambda A_0$ & 5 & 0 & 4 & 3\\
    Two multipliers, $\lambda A_0+\mu\,\partial_i A^i$ & 6 & 0 & 8 & 2\\
    \hline\hline
  \end{tabular*}
\end{table}

The auxiliary multipliers help identify which equations survive gauge fixing. When the consistency conditions force all of them to vanish, the original field equations hold on the gauge surface. A nonzero multiplier can compensate for a violation of an original constraint, as in Eq.~\eqref{eq:gf-single-C}. With both conditions imposed, preservation of the Coulomb condition forces $\lambda$ to vanish and restores Gauss's law.

\subsubsection[The connection equations in covariant \texorpdfstring{$f(\Q)$}{f(Q)} gravity]{The connection equations in covariant \texorpdfstring{$f(\Q)$}{f(Q)} gravity}
\label{sec:gf-implications}

The Maxwell example distinguishes a constraint from the equation that preserves it. After eliminating $A_0$, the spatial equations imply $\partial_t(\partial_i E^i)=0$. The original theory also requires $\partial_i E^i=0$ on the initial hypersurface.

Could imposing the coincident gauge in Eq.~\eqref{eq:action} similarly remove a restriction on the initial data? Setting $\xi^a=x^a$ eliminates the four variations with respect to the fields that parametrize the connection. In vacuum $f(\Q)$ gravity, diffeomorphism invariance of the covariant action gives the Noether identity (see Eq.~(4.5) of the arXiv version of Ref.~\cite{fq230802250})
\begin{equation}
  \Dc_\alpha\!\left(
    \frac{2g^{\alpha\nu}}{\sqrt{-g}}\frac{\delta S}{\delta g^{\nu\mu}}
  \right)
  +\frac{1}{\sqrt{-g}}\frac{\delta S}{\delta\xi^a}\,\partial_\mu\xi^a
  \equiv 0.
  \label{eq:gf-noether}
\end{equation}
When the ten metric equations $\delta S/\delta g^{\mu\nu}=0$ hold, this identity reduces to $(\delta S/\delta\xi^a)\,\partial_\mu\xi^a=0$.
Wherever the Jacobian $\partial_\mu\xi^a$ is invertible, all four connection equations $\delta S/\delta\xi^a=0$ therefore follow.
Since $\xi^a=x^a$ leaves the metric variations unrestricted, the gauge-fixed action yields the ten metric equations evaluated in the coincident gauge. Under the stated invertibility condition, imposing this gauge in the action therefore removes no independent connection equation.

Our Hamiltonian analysis of $f(\Q)$ gravity is confined to the gauge-fixed action. Equation~\eqref{eq:count} gives eight physical D.o.f.\ per spatial point in the coincident gauge on the branch where $f''(\phi)\ne0$, $\varphi\ne0$ and $k_\chi\ne0$. An independent check of this count in the covariant formulation would require retaining the connection fields, following the full BD constraint chain to closure and classifying all independent constraints.
\endgroup

%% file: conclusions.tex
\section[Conclusions]{Conclusions}
\label{sec:conclusions}

\begingroup
\linespread{0.925}\selectfont
In this work, we have extended the BD algorithm to a class of field theories in which the primary constraints involve spatial derivatives of the fields.
In such theories, the PBs among the primary constraints may contain spatial derivatives of the Dirac delta distribution, causing the primary consistency conditions to become PDEs for the Lagrange multipliers.
When this occurs, the conventional BD procedure of solving a system of linear algebraic equations to determine the multipliers and identify secondary constraints can no longer be applied directly.

To investigate under what conditions such PDEs arise, we considered the general class of actions given in Eq.~\eqref{eq:bd-action}, in which the coefficients of the terms linear in the velocities are arbitrary functions of the fields and their first spatial derivatives.
We derived the general form of the multiplier equations~\eqref{eq:bd-multiplier} and found that whether spatial derivatives of the multipliers enter the primary consistency conditions is determined entirely by the symmetric part of the matrix $P^i_{AB}$, through $S^i_{AB}=2P^i_{(AB)}$ defined in Eq.~\eqref{eq:bd-coefficients}.
When $S^i_{AB}=0$, all spatial derivatives of the multipliers cancel, and the conventional algebraic procedure remains applicable.
When $S^i_{AB}$ is nonvanishing, the consistency conditions form a system of first-order inhomogeneous linear PDEs for the multipliers, as given in Eq.~\eqref{eq:bd-differential}.

In the latter case, proceeding with the BD algorithm requires us to address two questions.
For given spatial boundary conditions, do the multiplier equations admit a solution for every set of initial data satisfying the primary constraints?
If a solution exists, is it unique?
According to Eq.~\eqref{eq:bd-velocity}, the Lagrange multipliers are precisely the field velocities that cannot be determined from the definitions of the conjugate momenta.
The absence of a solution therefore implies that no choice of these velocities can preserve all the primary constraints in time.
Requiring the multiplier equations to admit a solution may thus impose further restrictions on the initial data.
To identify these restrictions, we used the left zero modes of the primary constraint operator $\widehat{\M}$ to eliminate both the multipliers and their spatial derivatives, obtaining the compatibility conditions~\eqref{eq:bd-compatibility}.
Any new restrictions independent of the existing constraints constitute secondary constraints.
On the other hand, since the difference between any two solutions satisfies the corresponding homogeneous equations, the right zero modes satisfying the homogeneous boundary conditions characterize the arbitrariness left in the multipliers by the primary consistency conditions.

Finding the left and right zero modes of a differential operator with variable coefficients can be difficult in general.
We showed that, for general inhomogeneous linear perturbations about a spatially homogeneous background, the coefficient matrices of the differential operator acting on the multiplier perturbations depend only on time, as shown in Eq.~\eqref{eq:bd-effective}.
More generally, whenever the primary constraint operator is invariant under spatial translations, a spatial Fourier transform reduces the multiplier PDEs to an independent system of linear algebraic equations for each momentum mode, as given in Eq.~\eqref{eq:bd-symbol}.
Since the coefficient matrix depends explicitly on the momentum, different momentum modes of the same theory can exhibit different constraint structures and even different numbers of physical D.o.f.

For rank-deficient modes, we derived the necessary and sufficient conditions~\eqref{eq:bd-mode-compatibility} for the multiplier equations to admit a solution.
When these compatibility conditions give rise to secondary constraints, we further showed that the arbitrary amplitudes in the homogeneous solution are precisely the undetermined Lagrange multipliers in the total Hamiltonian, as expressed in Eq.~\eqref{eq:bd-general-secondary}.
Requiring the secondary constraints to be preserved in time then yields a new system of equations~\eqref{eq:bd-residual} for the remaining multipliers, allowing us to determine which multipliers remain arbitrary and whether higher-order constraints arise.
The two-scalar model in Appendix~\ref{sec:bd-example} illustrates this mechanism.
Although the primary constraint operator possesses zero modes throughout the plane $k_1=0$, the secondary consistency conditions~\eqref{eq:bd-scalar-residual} fix the multipliers for every nonzero momentum mode on this plane.
Only the spatial zero mode retains gauge freedom.

For systems in which the constraint chain closes at the secondary stage, let $r$ denote the rank of the primary constraint matrix, $a$ the number of independent secondary constraints, and $b$ the rank of the mixed PB matrix between the secondary constraints and the remaining primary constraints.
Using the Jacobi identity and the closure of the constraint chain, we established the rank relation~\eqref{eq:bd-dirac-rank}, from which we obtained the numbers of first- and second-class constraints in Eq.~\eqref{eq:bd-classes} and the physical D.o.f.\ count in Eq.~\eqref{eq:bd-count-secondary},
\begin{equation*}
  N_{\mathrm{DoF}}^{(2)}
  =M+\frac{r}{2}-(a-b).
\end{equation*}
When every secondary constraint pairs with a primary constraint, the theory has $M+r/2$ physical D.o.f.
Each unpaired secondary constraint admits a first-class representative and removes one additional physical D.o.f.
For systems in which the constraint chain closes at a higher stage, the corresponding counting formula is given in Eq.~\eqref{eq:bd-count-final}.

As an application of this framework, we revisited the Hamiltonian structure of four-dimensional vacuum $f(\Q)$ gravity in the coincident gauge.
The terms linear in $\dot N^i$ and $\dot\varphi$ in the ADM Lagrangian density~\eqref{eq:adm} give rise to the spatial derivatives in the primary constraints~\eqref{eq:primary}.
However, the corresponding coefficients satisfy $P^j_{i\varphi}=-P^j_{\varphi i}$, as shown in Eq.~\eqref{eq:fq-gradient-coefficients}.
Consequently, $S^j_{AB}$ vanishes identically, and the primary consistency conditions reduce to the pointwise system of linear algebraic equations~\eqref{eq:primary-consistency}.
When the spatial gradients of $F=\sqrt h/N$ and $\varphi$ are linearly independent, the primary constraint matrix~\eqref{eq:fq-primary-matrix} has rank four.
Its unique null direction yields a single secondary constraint~\eqref{eq:secondary}, leaving the component $u\chi^i$ of the shift velocity along $\chi^i$ undetermined.

Since the secondary constraint itself involves spatial derivatives of the shift, its preservation in time could still lead to a PDE for $u$.
We found that all terms involving $\partial_i u$ are proportional to $\chi^j\partial_j\varphi$, which vanishes identically by the definition of the null vector in Eq.~\eqref{eq:fq-null-direction}.
The remaining multiplier therefore satisfies the algebraic equation~\eqref{eq:mult-residual}.
When $k_\chi=-2F\chi^i\chi^j\partial_i\partial_j\varphi\neq0$, this equation uniquely determines the last multiplier, the constraint chain closes, and all six constraints are second class.
We also showed that these nondegeneracy conditions hold on a nonempty, relatively open subset of the constraint surface.
On this branch, $M=6$, $r=4$, and $a=b=1$.
Substituting these values into Eq.~\eqref{eq:bd-count-secondary} reproduces the result~\eqref{eq:count},
\begin{equation*}
  \boxed{N_{\mathrm{DoF}}=8.}
\end{equation*}
We further obtained explicit expressions for all five Lagrange multipliers in Eq.~\eqref{eq:mult-final}, expressing $\dot N$, $\dot N^i$, and $\dot\varphi$ entirely in terms of the canonical variables and their spatial derivatives.

This result also explains how a velocity Hessian of rank seven in $f(\Q)$ gravity is compatible with eight physical D.o.f.
The rank of the velocity Hessian counts the independent combinations of accelerations determined by the Euler--Lagrange equations.
A physical D.o.f., however, can also be described by a pair of first-order evolution equations.
As illustrated in Appendix~\ref{app:hessian}, terms linear in the velocities can contribute to the symplectic structure of the system while leaving the velocity Hessian unchanged.
The rank of the velocity Hessian therefore does not, in general, provide an upper bound on the number of physical D.o.f.

We also examined whether imposing the coincident gauge directly in the action removes any restrictions on the initial data of the original theory.
The Maxwell example illustrates how eliminating a field directly from the action can leave only an evolution equation that preserves the value of an original constraint, without requiring that value to vanish, as shown in Eqs.~\eqref{eq:gf-gauss} and~\eqref{eq:gf-gauss-propagation}.
In vacuum $f(\Q)$ gravity, wherever $\partial_\mu\xi^a$ is invertible, the Noether identity associated with diffeomorphism invariance ensures that all four connection equations follow from the ten metric equations.
Imposing the coincident gauge in the action therefore removes no independent connection equation.
A complete Hamiltonian analysis of covariant $f(\Q)$ gravity would provide an independent check of the D.o.f.\ count obtained in this work.

Finally, the nondegeneracy conditions derived in this work offer new insight into cosmological perturbations in $f(\Q)$ gravity.
On the spatially flat FLRW background~\eqref{eq:bd-flrw} in the coincident gauge, $F$ and $\varphi$ depend only on time and $N^i=0$.
Consequently, the primary constraint matrix~\eqref{eq:fq-primary-matrix} vanishes identically, and its rank drops from four to zero.
This background therefore lies outside the nondegenerate branch on which we obtained eight physical D.o.f.
The spatial symmetries of the background can thus directly affect the constraint structure.
As the background departs from spatial homogeneity, how do the dynamical modes of the nonlinear theory manifest themselves in the linear perturbation spectrum?
Do the D.o.f.\ absent from the linear spectrum on highly symmetric backgrounds reappear at higher orders in perturbation theory and lead to strong coupling?
These questions warrant further investigation.
\par
\endgroup

%% file: app-hessian.tex
\section[A rank-seven velocity Hessian and eight physical D.o.f.]{A rank-seven velocity Hessian and eight physical D.o.f.}
\label{app:hessian}

D'Ambrosio, Heisenberg, and Zentarra \cite{fq230802250} obtained a kinetic matrix of rank seven and inferred an upper bound of seven propagating D.o.f.
For the original Lagrangian density $N\sqrt h\,f(\Q)$, the Hessian with respect to the velocities of $q^I=(N,N^i,h_{ij})$ is
\begin{equation}
  \mathcal W^{(g)}_{IJ}
  = N\sqrt{h}\left[
      f'(\Q)\frac{\partial^2\Q}{\partial\dot{q}^I\partial\dot{q}^J}
      + f''(\Q)\frac{\partial\Q}{\partial\dot{q}^I}
               \frac{\partial\Q}{\partial\dot{q}^J}
    \right].
\end{equation}
In the divergence term of $N\sqrt h\,\Q$, the mixed derivatives in $-\partial_t(F\partial_iN^i)+\partial_i(F\dot N^i)$ cancel.
The remaining velocity terms from the divergence inside $N\sqrt{h}\,\Q$ are $-\dot{F}\partial_i N^i + \dot{N}^i\partial_i F$, so $\dot{N}$ and $\dot{N}^i$ enter $\Q$ linearly with derivatives
\begin{equation}
  \frac{\partial\Q}{\partial\dot{N}} = \frac{\partial_i N^i}{N^3}, \qquad
  \frac{\partial\Q}{\partial\dot{N}^i} = \frac{\beta_i}{N\sqrt{h}}.
\end{equation}
Quadratic velocity dependence comes exclusively from $K_{ij}K^{ij} - K^2$, giving
\begin{equation}
  \frac{\partial^2\Q}{\partial\dot{h}_{ij}\partial\dot{h}_{kl}}
  = \frac{h^{i(k}h^{l)j} - h^{ij}h^{kl}}{2N^2}.
\end{equation}
This $6\times 6$ block is invertible on both the trace and traceless subspaces and is the only nonzero block of the Hessian of $\Q$.
The rank-one outer product $(\partial\Q/\partial\dot{q}^I)(\partial\Q/\partial\dot{q}^J)$ raises the rank by at most one, so $\rankof\mathcal W^{(g)} \le 7$.
For any fixed spatial index $i$ with $\beta_i \ne 0$, expanding the corresponding $7\times 7$ principal minor yields
\begin{equation}
  \det\mathcal W^{(g)}_{(N^i,h)}
  = (N\sqrt{h})^7 \bigl(f'\bigr)^6 f''
    \left(\frac{\beta_i}{N\sqrt{h}}\right)^2
    \det\!\left[\frac{\partial^2\Q}{\partial\dot{h}\,\partial\dot{h}}\right]
  \ne 0,
\end{equation}
where the determinant is taken over the six independent components of $h_{ij}$.
Since $\chi \ne 0$ guarantees at least one nonzero $\beta_i$, we have $\rankof\mathcal W^{(g)} = 7$ throughout the generic region.

The rank of $\mathcal W^{(g)}$ counts the independent combinations of accelerations determined by the Euler--Lagrange equations at fixed fields and velocities.
It does not in general bound the number of canonical pairs from above, since terms linear in velocities can contribute to the symplectic form \cite{FaddeevJackiw1988}.

For a concrete counterexample, consider three coordinates $(x,y,z)$ with Lagrangian
\begin{equation}
  L = \frac{1}{2}\dot z^2 + y\dot x - \frac{1}{2}(x^2+y^2+z^2).
\end{equation}
The velocity Hessian is $\operatorname{diag}(0,0,1)$ and has rank one.
The momenta are $\pi_x=y$, $\pi_y=0$ and $\pi_z=\dot z$, so the two primary constraints satisfy
\begin{equation}
  \{\pi_x-y,\pi_y\}=-1.
\end{equation}
They are second class and their preservation fixes both multipliers.
The system therefore has $(2\times 3-2)/2=2$ physical D.o.f.
The Euler--Lagrange equations are
\begin{equation}
  \dot x=y,\qquad \dot y=-x,\qquad \ddot z+z=0.
\end{equation}
The first two equations require independent initial values for $x$ and $y$, which form a canonical pair on the constraint surface.
The second-order equation supplies the other pair, $(z,\dot z)$.

In the scalar representation of $f(\Q)$ gravity, the terms linear in $\dot N^i$ and $\dot\varphi$ in Eq.~\eqref{eq:adm} contribute to the primary constraints~\eqref{eq:primary} but leave the velocity Hessian unchanged. When $\chi\ne0$, the primary bracket matrix has rank four, so the primary consistency conditions fix four multiplier combinations and yield a single secondary constraint. For $k_\chi\ne0$, preserving this constraint fixes the last multiplier. This explains how the eight physical D.o.f.\ in Eq.~\eqref{eq:count} are compatible with a rank-seven Hessian in the original metric formulation. For an explicit construction of the eight canonical pairs, see Song, Chen, and Gao \cite{fq261222079}.

%% file: app-bd.tex
\section[Rank of the Dirac bracket matrix at the secondary stage]{Rank of the Dirac bracket matrix at the secondary stage}
\label{app:bd-iic}

We derive Eq.~\eqref{eq:bd-dirac-rank} for Cases~IIC-1 and IIC-2, in which the constraint chain closes on $\Gamma_2$.
We use the real basis of Eq.~\eqref{eq:bd-general-secondary} on a regular branch of constant ranks.
The secondary constraints are independent on $\Gamma_1$ and arise directly from the consistency conditions for $\Psi_{(\bar\alpha)}$.

\subsection{\texorpdfstring{Paired and unpaired constraints}{Paired and unpaired constraints}}

Since $\rankof\mathcal W=b$, we can choose $b$ primary and $b$ secondary combinations whose mixed bracket is $I_b$. Their Dirac bracket matrix is
\begin{equation*}
  \begin{pmatrix}
    0&-I_b\\
    I_b&\mathcal F_{11}
  \end{pmatrix},
\end{equation*}
which is invertible for any $\mathcal F_{11}$. These $b$ pairs therefore constitute $2b$ second-class constraints.

The $d-b$ independent right null vectors of $\mathcal W$ select the first-class primary combinations, since
\begin{equation*}
  \mathcal W v=0
  \quad\Longrightarrow\quad
  \{\Phi_{(\bar\alpha)},v^\beta\Psi_{(\beta)}\}_*\approx_2 0.
\end{equation*}

If $b=a$, every secondary constraint belongs to one of these pairs, so $\rankof\mathbb D_*=2b$.

For $b<a$, the left null vectors used to derive Eq.~\eqref{eq:bd-tertiary-test} from Eq.~\eqref{eq:bd-residual} also select the $a-b$ unpaired secondary constraints,
\begin{equation}
  \begin{aligned}
    \Phi_0&:=U\Phi,\\
    \{\Phi_0,\Psi\}_*&\approx_2 U\mathcal W\approx_2 0,\\
    \{\Phi_0,\Phi_0\}_*&\approx_2 U\mathcal F U^T.
  \end{aligned}
  \label{eq:bd-restricted}
\end{equation}
Since the mixed bracket of the paired constraints is $I_b$, we can add linear combinations of the paired primary constraints to $\Phi_0$ so that its brackets with the paired secondary constraints vanish on $\Gamma_2$.
By Eq.~\eqref{eq:bd-restricted}, this leaves the mutual brackets of the components of $\Phi_0$ unchanged on $\Gamma_2$. Hence
\begin{equation}
  \rankof\mathbb D_*=2b+\rankof(U\mathcal F U^T).
  \label{eq:bd-rank-split}
\end{equation}
It remains to show that $U\mathcal F U^T\approx_2 0$.

Choose a smooth solution for the multipliers and a smooth basis $U$ of the left kernel of $\mathcal W$ on $\Gamma_2$.
Extend both locally off $\Gamma_2$, retaining their phase-space dependence in all nested PBs.
With $D=\partial_t+\{\,\cdot\,,H_T\}$, closure means that $D\mathcal T_I\approx_2 0$ for every constraint $\mathcal T_I$ in $(\Theta,\Psi,\Phi)$.
A function $f\approx_2 0$ is locally a linear combination of the $\mathcal T_I$, so $Df\approx_2 0$ as well.
We use the original canonical PB throughout the time evolution.

\subsection{Symmetry of the mixed bracket}

The Jacobi identity and the time independence of the canonical PB give
\begin{equation}
  D\{F,G\}=\{DF,G\}+\{F,DG\}.
  \label{eq:bd-jacobi-d}
\end{equation}
Since $\{\Psi_{(\alpha)},\Psi_{(\beta)}\}\approx_1 0$ and the evolution preserves the primary constraints on $\Gamma_2$,
\begin{equation}
  0\approx_2 D\{\Psi_{(\alpha)},\Psi_{(\beta)}\}
    =\{D\Psi_{(\alpha)},\Psi_{(\beta)}\}
      -\{D\Psi_{(\beta)},\Psi_{(\alpha)}\}.
  \label{eq:bd-mixed-jacobi}
\end{equation}
By regularity of $\Gamma_1$, $D\Psi_{(\bar\alpha)}-\Phi_{(\bar\alpha)}$ and $D\Psi_{(\mathring{\alpha})}$ are combinations of primary constraints.
Their PBs with each $\Psi_{(\beta)}$ vanish on $\Gamma_1$, so they drop out of Eq.~\eqref{eq:bd-mixed-jacobi}.
Taking $(\alpha,\beta)=(\bar\alpha,\bar\beta)$ and $(\bar\alpha,\mathring{\beta})$ in turn gives
\begin{equation}
  \mathcal W_{\bar\alpha\bar\beta}\approx_2
       \mathcal W_{\bar\beta\bar\alpha},
  \qquad
  \mathcal W_{\bar\alpha\mathring{\beta}}\approx_2 0.
  \label{eq:bd-W-symmetry}
\end{equation}
The zero columns show that the $\Psi_{(\mathring{\alpha})}$ are first class.
By symmetry of the first block, each row $u_s$ of $U$ gives a right null vector $(u_s,0)^T$ of $\mathcal W$ on $\Gamma_2$. Indeed, setting $P_s:=u_s^{\bar\alpha}\Psi_{(\bar\alpha)}$ gives
\begin{equation*}
  \{\Phi_{(\bar\beta)},P_s\}\approx_2
  \mathcal W_{\bar\beta\bar\alpha}u_s^{\bar\alpha}
  \approx_2 (u_s\mathcal W)_{\bar\beta}\approx_2 0 .
\end{equation*}
Since $P_s$ also commutes weakly with all primary constraints, it is first class.

\subsection{Time evolution of the first-class primary combinations}

Applying Eq.~\eqref{eq:bd-jacobi-d} again, we obtain
\begin{equation}
  \{DP_s,\mathcal T_I\}
    =D\{P_s,\mathcal T_I\}-\{P_s,D\mathcal T_I\}\approx_2 0 .
  \label{eq:bd-first-class-evolution}
\end{equation}
The first term vanishes weakly because $\{P_s,\mathcal T_I\}\approx_2 0$ and $D$ preserves $\Gamma_2$.
For the second term, regularity and closure give $D\mathcal T_I=V_I{}^J\mathcal T_J$ locally, and $P_s$ is first class.
Thus $\{P_s,D\mathcal T_I\}\approx_2 V_I{}^J\{P_s,\mathcal T_J\}\approx_2 0$.
Here we need the secondary constraints themselves to be preserved on $\Gamma_2$.

\subsection{The unpaired secondary constraints}

Differentiating $P_s$ gives, for suitable coefficients $A_s^i$ and $B_s^\alpha$,
\begin{equation}
  DP_s=\Phi_{0s}+A_s^i\Theta_i+B_s^\alpha\Psi_{(\alpha)}.
  \label{eq:bd-completed-secondary}
\end{equation}
The term $(Du_s^{\bar\alpha})\Psi_{(\bar\alpha)}$ contributes only to $B_s^\alpha$.
Equation~\eqref{eq:bd-first-class-evolution} proves that $DP_s$ is the desired first-class representative.
Since $\{\Theta_i,F\}_*=0$ for every $F$ and both $\{\Psi,\Psi\}_*$ and $\{\Phi_0,\Psi\}_*$ vanish weakly, the primary terms in Eq.~\eqref{eq:bd-completed-secondary} drop out on $\Gamma_2$. It follows that
\begin{equation}
  0\approx_2\{DP_s,DP_t\}_*
  \approx_2\{\Phi_{0s},\Phi_{0t}\}_*
  \approx_2(U\mathcal F U^T)_{st}.
  \label{eq:bd-unpaired-zero}
\end{equation}
Hence $\mathcal F_0:=\{\Phi_0,\Phi_0\}_*$ has rank $\rho=0$ on $\Gamma_2$.
Substituting this result into Eq.~\eqref{eq:bd-rank-split} gives $\rankof\mathbb D_*=2b$ also for $b<a$.

%% file: app-scalars.tex
\section[Mode-dependent constraints in a two-scalar model]{Mode-dependent constraints in a two-scalar model}
\label{sec:bd-example}

\subsection{Primary constraints and singular momenta}

We now consider a model of two scalar fields to illustrate how different momentum modes of the same system can realize Cases~IIA, IIB, and IIC.
Take space to be a three-torus $T^3$ with periods $L_i$ in the three coordinate directions.
Both the fields and their conjugate momenta obey periodic boundary conditions.
The Lagrangian density is
\begin{equation}
  \La=(mq^2+a^i\partial_i q^2)\dot q^1
       +b^i(\partial_i q^1)\dot q^2
       -\frac12\bigl(|\nabla q^1|^2+|\nabla q^2|^2\bigr).
  \label{eq:bd-scalar-lagrangian}
\end{equation}
Here $m,a^i,b^i$ are real constants and $q^1,q^2$ are two real scalar fields.
In this case $M=0$ and $N=2$.
The definitions of the conjugate momenta give two primary constraints,
\begin{equation}
  \Co_1=\pi_1-mq^2-a^i\partial_i q^2\approx 0,
  \qquad \Co_2=\pi_2-b^i\partial_i q^1\approx 0.
  \label{eq:bd-scalar-primary}
\end{equation}
The canonical Hamiltonian and the source are, respectively,
\begin{equation}
  H_c=\frac12\int_{T^3}d^3x\,\bigl(|\nabla q^1|^2+|\nabla q^2|^2\bigr),
  \qquad \B_A=-\frac{\delta H_c}{\delta q^A}=\nabla^2 q^A,
  \qquad A=1,2.
  \label{eq:bd-scalar-source}
\end{equation}
Writing $c^i=a^i+b^i$, we have
\begin{equation*}
  K=\begin{pmatrix}0&-m\\m&0\end{pmatrix},
  \qquad S^i=\begin{pmatrix}0&c^i\\c^i&0\end{pmatrix},
  \qquad \widehat{\M}=
    \begin{pmatrix}0&-m-c^i\partial_i\\m-c^i\partial_i&0\end{pmatrix}.
\end{equation*}
For simplicity, we take $\mathbf{c}=(c,0,0)$ with $c\ne 0$, i.e., we choose $\mathbf{c}$ along one of the periodic directions of the torus.
With $k_i=2\pi n_i/L_i$ and $n_i\in\mathbb{Z}$, Eq.~\eqref{eq:bd-symbol} becomes
\begin{equation}
  \underbrace{\begin{pmatrix}
      0&-m-\mathrm{i}ck_1\\
      m-\mathrm{i}ck_1&0
    \end{pmatrix}}_{\widetilde{\M}(k)}
  \begin{pmatrix}\widetilde{\lambda}^1\\ \widetilde{\lambda}^2\end{pmatrix}
    \mathrel{\stackrel{!}{\approx}}|\mathbf{k}|^2\begin{pmatrix}\widetilde q^1\\ \widetilde q^2\end{pmatrix},
  \qquad \det\widetilde{\M}(k)=m^2+c^2k_1^2.
  \label{eq:bd-scalar-symbol}
\end{equation}
If $m\ne 0$, all modes fall into Case~IIA.
Both multipliers are uniquely determined, both primary constraints are second class, and each real mode has one physical D.o.f.
If $m=0$, the same conclusions hold for modes with $k_1\ne 0$.
We now focus on modes with $k_1=0$ when $m=0$.

\subsection{Averaging along the periodic direction and secondary constraints}

The conditions for preserving the primary constraints in time now read
\begin{equation}
  \nabla^2 q^1-c\partial_1\lambda^2\mathrel{\stackrel{!}{\approx}} 0,
  \qquad \nabla^2 q^2-c\partial_1\lambda^1\mathrel{\stackrel{!}{\approx}} 0.
  \label{eq:bd-scalar-equations}
\end{equation}
The solutions of the homogeneous equations are arbitrary functions independent of $x^1$.
Let $x_\perp=(x^2,x^3)$ and define
\begin{equation}
  \bar f(x_\perp)=\frac{1}{L_1}\int_0^{L_1}dx^1\,f(x^1,x_\perp),
  \qquad \nabla_\perp^2=\partial_2^2+\partial_3^2.
  \label{eq:bd-average}
\end{equation}
We average Eq.~\eqref{eq:bd-scalar-equations} along $x^1$.
Periodicity gives $\overline{\partial_1\lambda^A}=\overline{\partial_1^2 q^A}=0$, so the compatibility conditions are
\begin{equation}
  \Phi_A(x_\perp):=\overline{\B}_A(x_\perp)
     =\nabla_\perp^2\bar q^A(x_\perp)\mathrel{\stackrel{!}{\approx}} 0,
  \qquad A=1,2.
  \label{eq:bd-scalar-secondary}
\end{equation}
These conditions also follow directly from Eq.~\eqref{eq:bd-scalar-symbol}.
Setting $k_1=0$ and writing $\mathbf{k}_\perp=(k_2,k_3)$, we obtain
\begin{equation}
  \widetilde{\Phi}_A(\mathbf{k}_\perp)
    =-|\mathbf{k}_\perp|^2\widetilde q^A(0,\mathbf{k}_\perp)\mathrel{\stackrel{!}{\approx}} 0.
  \label{eq:bd-transverse}
\end{equation}
For $\mathbf{k}_\perp\ne 0$, Eq.~\eqref{eq:bd-transverse} gives two independent secondary constraints.
For $\mathbf{k}_\perp=0$, its left-hand side vanishes identically.
We therefore cannot use this equation to set the spatially constant part of $\bar q^A(x_\perp)$ to zero.

On the constraint surface where Eq.~\eqref{eq:bd-scalar-secondary} holds, we choose a particular solution with zero average along $x^1$.
The general solution of Eq.~\eqref{eq:bd-scalar-equations} is then
\begin{equation}
  \lambda^1=\frac1c\partial_1^{-1}\nabla^2 q^2+u^1(t,x_\perp),
  \qquad
  \lambda^2=\frac1c\partial_1^{-1}\nabla^2 q^1+u^2(t,x_\perp).
  \label{eq:bd-scalar-solution}
\end{equation}
Here $\partial_1^{-1}$ acts only on modes with $k_1\ne 0$ and is represented in Fourier space by $1/(\mathrm{i}k_1)$.
At this stage $u^A=\bar\lambda^A$ are still arbitrary functions.
Using $\dot q^A=\lambda^A$ and requiring the secondary constraints to be preserved in time, we find
\begin{equation}
  \dot\Phi_A=\nabla_\perp^2\bar\lambda^A=\nabla_\perp^2 u^A\mathrel{\stackrel{!}{\approx}} 0,
  \qquad \widehat{\mathcal{W}}=\nabla_\perp^2\,\mathbf{1}_2.
  \label{eq:bd-scalar-residual}
\end{equation}
Thus the first-order multiplier equations in three spatial dimensions obtained from the primary constraints reduce, at the secondary stage, to second-order equations in two spatial dimensions for the two remaining functions.
Since both functions $u^A$ satisfy periodic boundary conditions on the transverse torus $T^2$, the solutions of Eq.~\eqref{eq:bd-scalar-residual} are $u^A=C^A(t)$.
Only two arbitrary functions of time remain.

\subsection{Constraint classification and \texorpdfstring{D.o.f.}{D.o.f.}\ for each momentum mode}

To classify the secondary constraints in Eq.~\eqref{eq:bd-scalar-secondary}, we average Eq.~\eqref{eq:bd-scalar-primary} along $x^1$.
The fundamental PBs give
\begin{equation}
  \begin{aligned}
    \{\bar q^A(x_\perp),\bar{\Co}_B(y_\perp)\}
      &=\frac{\delta^A_B}{L_1}\delta^{(2)}_{T^2}(x_\perp-y_\perp),\\
    \{\Phi_A(x_\perp),\bar{\Co}_B(y_\perp)\}
      &=\frac{\delta_{AB}}{L_1}\nabla_{\perp,x}^2
        \delta^{(2)}_{T^2}(x_\perp-y_\perp).
  \end{aligned}
  \label{eq:bd-averaged-brackets}
\end{equation}
Here $\delta^{(2)}_{T^2}$ is the periodic delta distribution on the transverse torus.
Since the corresponding multiplier term in the total Hamiltonian is $L_1\int d^2x_\perp\,u^A\bar{\Co}_A$, Eq.~\eqref{eq:bd-averaged-brackets} reproduces Eq.~\eqref{eq:bd-scalar-residual} exactly.

\subparagraph{Modes with nonzero transverse momentum.}
For $k_1=0$ and $\mathbf{k}_\perp\ne 0$, the Fourier representation of the mixed bracket is $-|\mathbf{k}_\perp|^2\delta_{AB}/L_1$, which has rank two.
Each secondary constraint pairs with one of the two averaged primary constraints, and all four constraints are second class.
Here $r=0$ and $a=b=2$, so this is Case~IIC-1.
By Eq.~\eqref{eq:bd-count-paired}, this mode has no physical D.o.f.

\subparagraph{The spatial zero mode.}
For $\mathbf{k}=0$, the integral of Eq.~\eqref{eq:bd-scalar-secondary} over $T^2$ vanishes identically, and no new secondary constraints arise.
Integrating Eq.~\eqref{eq:bd-scalar-primary} over all of space and using periodicity, we obtain
\begin{equation}
  \Psi_A^{(0)}=\int_{T^3}d^3x\,\Co_A(x)
    =\int_{T^3}d^3x\,\pi_A(x)\mathrel{\approx_1} 0,\qquad A=1,2.
  \label{eq:bd-global}
\end{equation}
These two constraints have vanishing PBs with all primary and secondary constraints, and
$\{\Psi_A^{(0)},H_c\}=\int_{T^3}d^3x\,\nabla^2 q^A=0$.
They are therefore first class, and this mode falls into Case~IIB.
The gauge transformations they generate are
\begin{equation}
  \delta q^A(x,t)=\{q^A(x,t),\epsilon^B(t)\Psi_B^{(0)}\}=\epsilon^A(t).
  \label{eq:bd-shifts}
\end{equation}
The two arbitrary functions of time left in Eq.~\eqref{eq:bd-scalar-residual} thus correspond to spatially uniform shifts of the two fields.
The two first-class constraints remove precisely the two canonical pairs of the zero mode, so this mode also has no physical D.o.f.

Table~\ref{tab:bd-scalar-modes} summarizes the count for each mode when $m=0$, $\mathbf{c}=(c,0,0)$, and $c\ne 0$.

\begin{table}[htb]
  \centering
  \caption{Constraint classification and physical D.o.f.\ for different momentum modes of the \mbox{two-scalar model}.}
  \label{tab:bd-scalar-modes}
  \vspace{.6em}
  \small
  \renewcommand{\arraystretch}{1.25}
  \begin{tabular*}{\linewidth}{@{\extracolsep{\fill}}lccccc@{}}
    \hline\noalign{\vskip 2pt}
    Momentum mode & Case
      & \begin{tabular}{@{}c@{}}Secondary\\constraints\end{tabular}
      & \begin{tabular}{@{}c@{}}First-class\\constraints\end{tabular}
      & \begin{tabular}{@{}c@{}}Second-class\\constraints\end{tabular}
      & $N_{\mathrm{DoF}}$\\
    \noalign{\vskip 2pt}\hline\noalign{\vskip 2pt}
    $k_1\ne 0$ & IIA & 0 & 0 & 2 & 1\\
    $k_1=0,\ \mathbf{k}_\perp\ne 0$ & IIC-1 & 2 & 0 & 4 & 0\\
    $\mathbf{k}=0$ & IIB & 0 & 2 & 0 & 0\\
    \noalign{\vskip 2pt}\hline
  \end{tabular*}
  \par\smallskip
  \raggedright\normalsize
  All counts are per independent real Fourier component.\par
\end{table}

\noindent
Although the primary constraint operator has zero modes throughout the plane $k_1=0$, preserving the secondary constraints in time completely fixes the multipliers for every mode on that plane with nonzero transverse momentum.
Only the spatial zero mode retains gauge freedom.